\documentclass[aps,prb,10pt,twocolumn,showpacs,superscriptaddress,floatfix]{revtex4-2}  
\usepackage{ucs}
\usepackage{natbib}
\usepackage{graphicx}  
\usepackage{bm}        
\usepackage{amssymb}   
\usepackage{amsmath}
\usepackage{color}
\usepackage{CJK}
\usepackage{times}
\usepackage{verbatim}
\usepackage{mathrsfs}
\usepackage{hyperref}
\usepackage[normalem]{ulem}
\usepackage{physics}
\hypersetup{colorlinks = True, urlcolor=blue, linkcolor=blue, citecolor=blue}

\newcommand{\up}{\uparrow}
\newcommand{\dw}{\downarrow}

\newcommand{\bg}{\begin{pmatrix}}
\newcommand{\ed}{\end{pmatrix}}
\newcommand{\dg}{\dagger}

\newcommand{\al}{\alpha}

\newcommand{\kp}{\kappa}
\newcommand{\ld}{\lambda}

\newcommand{\dt}{\delta}

\usepackage{cancel}
\usepackage{comment}

\usepackage{newtxmath}
\usepackage{comment}
\hypersetup{colorlinks = True, urlcolor=blue, linkcolor=blue, citecolor=blue}

\newcommand{\sgn}{\mathrm{sgn}}

\newcommand{\calH}{\mathcal{H}}
\newcommand{\calV}{\mathcal{V}}
\newcommand{\calI}{\mathcal{I}}

\newcommand{\calT}{\mathcal{T}}
\newcommand{\calR}{\mathcal{R}}
\newcommand{\calM}{\mathcal{M}}

\newcommand{\calU}{\mathcal{U}}

\newcommand{\om}{\omega}

\newcommand{\calP}{\mathcal{P}}

\newcommand{\calO}{\mathcal{O}}

\newif\ifdraftnotes
\draftnotestrue

\begin{document}
\title{Quantum dynamics of repeated Gutzwiller projection}
\author{Rui Wang}
\author{Elio J. König}
\author{Wen-Han Kao}
\email{wkao22@wisc.edu}
\affiliation{Department of Physics, University of Wisconsin--Madison, Madison, WI 53706, USA}

\begin{abstract}
{Local occupancy constraints play a central role in strongly correlated electron systems, where they are conventionally enforced energetically by interactions. Here we introduce a Floquet circuit of spinful fermions in which the same constraint is enforced by Gutzwiller projection onto single occupancy after each period of brickwork hopping. The resulting nonunitary dynamics couples singlet filtering to spin exchange, selecting a Dicke state as the unique nondecaying state in each conserved magnetization sector. An exact solution of the one-magnon spectrum reveals mode-dependent exceptional points separating purely relaxational and damped oscillatory modes. Global SU(2) symmetry extends these exact modes across magnetization sectors, and analytical arguments near both unitary limits identify the slowest nonstationary modes within the descendant multiplets. Many-body numerical simulations further characterize the crossover from diffusive relaxation to damped oscillatory dynamics through the evolution of Dicke fidelity, spin correlations, and entanglement entropy. These results establish stroboscopically enforced occupancy constraints as a route to nonunitary dynamics of strongly entangled quantum many-body states, revealing the interplay of singlet filtering, diffusive relaxation, and SWAP-driven state recurrence and oscillations.}
\end{abstract}

\maketitle
\raggedbottom



\section{Introduction and overview}
\label{sec:intro}

Strong electronic correlations arise when itinerant particle motion
competes with local restrictions on occupation. In condensed-matter physics, the Hubbard model provides the canonical example, where the kinetic term consists of two spin-resolved hopping channels, and the on-site repulsion penalizes their simultaneous occupation
\cite{Hubbard1963}.  At half filling and strong repulsion, the low-energy Hilbert space approaches the singly occupied sector. Nevertheless, strong but finite interaction can access virtual doublon--holon configurations, whose energetic elimination produces antiferromagnetic superexchange spin interaction. 
A complementary wavefunction perspective is provided by the 
Gutzwiller construction, which incorporates local correlations 
by suppressing doubly occupied configurations~\cite{Gutzwiller1963}.  At half filling, full Gutzwiller projection eliminates double occupancy, leaving exactly one fermion per site. This reduction to a spin-only Hilbert space also makes Gutzwiller projection a natural tool for constructing quantum spin-liquid wavefunctions from fermionic parton states~\cite{Ivanov2002,Sarma2026}. The strong-coupling Hubbard problem and Gutzwiller projection thus share the same local occupancy constraint, but enforce it in fundamentally different ways: through an energetic penalty and a direct wavefunction projection, respectively.

Recently, digital quantum simulations of Fermi-Hubbard dynamics have implemented coherent hopping and interactions as separate gate sequences on superconducting, trapped-ion, and neutral-atom quantum processors \cite{Barends2015,Arute2020,Hemery2024,Evered2025,Alam2025,Chowdhury2026,Hartnett2026}. This motivates a complementary dynamical question at the interface of condensed-matter physics and quantum information: what many-body evolution emerges when the unitary interaction step is replaced by repeated Gutzwiller projection onto single occupancy?

To address this question, we consider a circuit of spin-resolved hopping layers followed by local Gutzwiller projection after each Floquet period. We refer to this architecture as a \emph{Gutzwiller circuit}.
In analogy with the virtual processes underlying Schrieffer--Wolff perturbation theory in the Hubbard model~\cite{Schrieffer1966,Harris1967,MacDonald1988}, a finite hopping layer in the Gutzwiller circuit allows coherent excursions into the doublon--holon sector before the subsequent projection onto single occupancy removes the remaining charge excitations. The same local charge fluctuations that generate Hermitian superexchange through energetic elimination are thereby converted into nonunitary spin dynamics through repeated Gutzwiller projection.

Gutzwiller projection also has a natural quantum-information interpretation as a conditional nonunitary operation. In the fully projected, half-filled setting considered here, it selects singly occupied configurations without distinguishing the two spin orientations, thereby preserving quantum superpositions within the physical spin subspace. 
Quantum algorithms have developed ancilla-assisted filtering and linear-combination-of-unitaries schemes to implement Gutzwiller factors~\cite{Murta2021,Seki2022}, while more recent approaches use amplitude amplification to reduce the cost of preparing projected states~\cite{Kang2026}.
Measurement-assisted protocols based on parton constructions have also been developed to prepare long-range-entangled states using local adaptive circuits~\cite{Lu2022}. In contrast to these state-preparation approaches, repeated projection interspersed with hopping promotes the constraint itself to a dynamical ingredient.

This viewpoint places the Gutzwiller circuit within the broader framework of monitored quantum many-body dynamics, where coherent evolution and measurement backaction generate outcome-conditioned quantum trajectories~\cite{Fisher2023,Hamazaki2026}. Hybrid quantum circuits have established that this interplay can drive measurement-induced transitions in entanglement and purification~\cite{Li2018,Chan2019,Skinner2019,Jian2020,Gullans2020}. Related phenomena have also been investigated in monitored fermionic systems and circuits with conserved charges~\cite{Cao2019,Alberton2021,Agrawal2022,Fava2024}, as well as experimentally on quantum processors~\cite{Noel2022,Koh2023}. Importantly, fixing measurement outcomes rather than sampling them according to the Born rule can lead to distinct entanglement criticality, as demonstrated in monitored fermionic circuits and more recently in postselected random quantum circuits~\cite{Jian2023,Nambi2026}. 
Even without spatiotemporal randomness, repeated nonunitary evolution can exhibit nontrivial spectral and entanglement phenomena \cite{Gopalakrishnan2021,Granet2023,Wang2026}. Examples include robust oscillations in postselected Floquet spin chains \cite{Ravindranath2023}, as well as dark-state selection, oscillations, and exceptional points in periodic conditional measurement protocols \cite{Liu2022}.
Although measurements often suppress entanglement, suitably designed measurement protocols can also generate highly entangled states~\cite{Ippoliti2021}. Particularly relevant examples occur in two-component Fermi gases, where reactive collisions have been predicted to select Dicke-type spin states, with experimental evidence provided by the suppression of two-body losses \cite{FossFeig2012,Sponselee2019}.
Moreover, losses involving doubly occupied sites can favor ferromagnetic correlations over the antiferromagnetic correlations associated with the equilibrium repulsive Hubbard model \cite{Nakagawa2020,Honda2023}.

Here, we investigate a deterministic fixed-outcome trajectory, retaining the single-occupancy outcome at every site after each Floquet period. This isolates the interplay of coherent hopping, local singlet filtering, and spin exchange within a spatially locally constrained many-body time evolution. While our circuit may in principle be implemented by means of locally postselecting Born measurements, the exponential overhead of such a circuit is likely prohibitive. Instead, following basic ideas of
engineered dissipation
to prepare
correlated many-body states~\cite{Diehl2008,Kraus2008} as well as recent advances in ancilla-assisted quantum cooling algorithms~\cite{Polla2021QuantumCooling,Mi2024EngineeredDissipation,Lloyd2025QuasiparticleCooling}, we envision appropriately designed bath-couplings to introduce a local, non-unitary filtering gate that quasi-instantaneously relaxes the wave-function of even-parity states.

\begin{figure}
 \centering
 \includegraphics[width=1.0\linewidth]{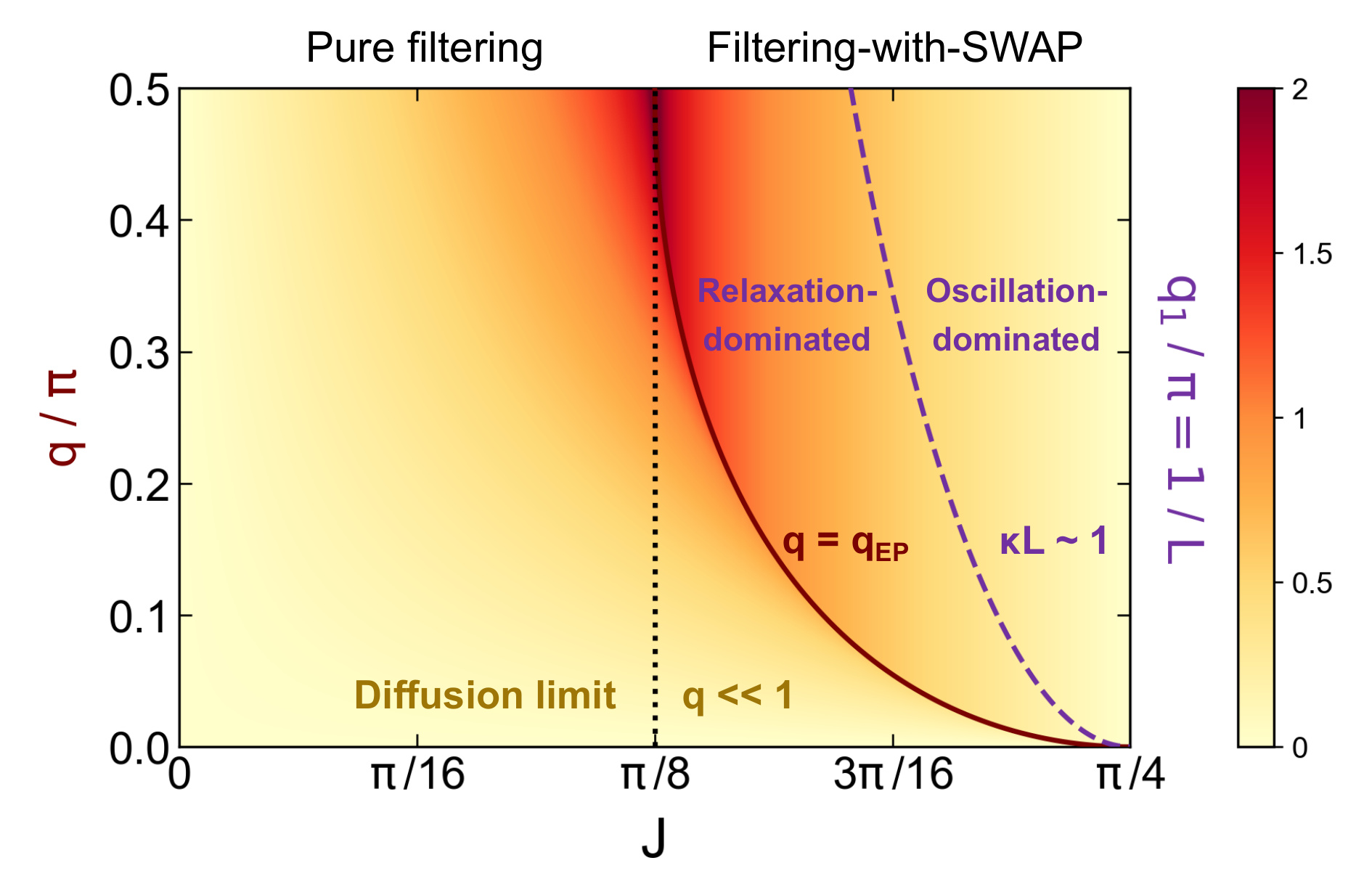}
 \caption{Overview of the local-gate, spectral, and many-body dynamical regimes of the Gutzwiller circuit. The color scale shows the decay rate $\Gamma(J,q)$ obtained from the exact one-magnon solution. The vertical dotted line at the triplet point $J=\pi/8$ separates the pure filtering regime from the filtering-with-SWAP regime of the projected local gate. The solid curve denotes the one-magnon exceptional-point boundary $q_{\mathrm{EP}}(J)$, separating overdamped modes on its left from underdamped modes on its right. Well below this boundary, the slow branch approaches the diffusive form $\Gamma(J,q)\simeq D(J)q^2$. The dashed curve marks the many-body crossover $\kappa L\sim1$ between relaxation-dominated and oscillation-dominated dynamics. To display this finite-size crossover on the same $J$-$q$ plane, the dashed curve is plotted by identifying $q$ with the lowest finite-size momentum $q_1=\pi/L$, such that $q_1/\pi=1/L$.}
 \label{fig:phase_diagram}
\end{figure}

In this work, we specifically focus on a one-dimensional Gutzwiller circuit built from a repeatedly applied brickwork sequence of unitary hopping gates followed by projection onto one fermion per physical site. We present extensive numerics complemented with analytical solutions which we summarize in the remainder of this introduction. Using the Jordan-Wigner transformation, the two fermion species are represented as parallel  $U(1)$-conserving qubit chains. 
For an open chain of even length, we show that the {nonunitary} Floquet {operator of the Gutzwiller circuit} can be represented exactly as a brickwork product of local two-site gates acting within the Gutzwiller-constrained Hilbert space. For each projected two-site gate, the triplet sector is transmitted with unit amplitude, while the singlet sector undergoes an excursion into the doublon--holon sector and returns to single occupancy with amplitude $\cos(4J)$, where $J$ parametrizes the elementary XY gate and corresponds to a fermionic hopping amplitude $2J$.
This survival amplitude defines a logarithmic filtering scale $\kappa(J)=-\ln|\cos(4J)|$ along with three special points: the local gate becomes the identity at $J=0$, a pure triplet projector at $J=\pi/8$, and a spin SWAP at $J=\pi/4$. An overview of the physical regimes of the Gutzwiller circuit is presented in Fig.~\ref{fig:phase_diagram} for $0<J<\pi/4$. Beyond this interval, the same sequence of regimes reappears in reverse order.

On the pure-filtering side, $0<J<\pi/8$, each projected local gate is equivalent to imaginary-time filtering by a ferromagnetic Heisenberg bond. This makes the contrast with Hubbard superexchange
particularly transparent. While antiferromagnetic superexchange
energetically favors local singlets and yields a $S_{\rm tot}=0$ ground state, repeated Gutzwiller projection selectively attenuates local singlet amplitudes and instead favors the maximal-spin sector, $S_{\rm tot}=L/2$. The full brickwork circuit thus provides a 
projection-driven counterpart of the familiar strong-coupling spin dynamics.

In our circuit, this maximal-spin selection persists beyond
the pure-filtering regime. Except for the two unitary endpoints, the Dicke state~\cite{Dicke1954} (see Sec.~\ref{sec:dicke-state}) is the unique nondecaying state within each fixed magnetization sector for $0 < J < \pi/4$.  Any initial state with nonzero overlap with this state converges to it under normalized postselected evolution. The long-time spin correlations and entanglement entropy approach the exact values of the corresponding Dicke state. This conditional preparation connects the Gutzwiller circuit to measurement-based approaches to Dicke-state engineering \cite{Stockton2004,Yu2026}.
In particular, adaptive circuits based on local SWAP measurements and feedback can prepare Dicke states without postselection \cite{Hauser2024,Dorstel2026}.
In contrast, our circuit selects the Dicke state through SU(2)-symmetric filtering, allowing us to resolve how singlet attenuation and spin permutations cooperate during the approach to the selected entangled state.

Although the Dicke state remains the attractor throughout $0<J<\pi/4$, the Floquet relaxation spectrum changes qualitatively as $J$ varies. We solve the one-magnon problem exactly and use global $SU(2)$ symmetry to identify its descendants in higher-magnon sectors. For each allowed nonzero wavenumber $q$, a pair of Floquet eigenvalues coalesces at a mode-dependent exceptional point (EP), defining the spectral boundary $q_{\rm EP}(J)$ shown in Fig.~\ref{fig:phase_diagram}. {Modes below this boundary remain purely relaxational, whereas modes above it form complex-conjugate pairs, $\lambda_{q,\pm}=e^{-\kappa(J)\pm i\omega_q(J)}$. These oscillatory one-magnon modes share a $q$-independent amplitude decay rate $\Gamma_q=\kappa(J)=-\ln|\cos(4J)|$, while their oscillation frequency $\omega_q(J)$ depends on both $q$ and $J$.}

At long wavelengths, however, a diffusive branch survives throughout the interior $0<J<\pi/4$.  Its decay rate takes the diffusive form
$\Gamma(J,q) \simeq D(J)q^2$, with diffusion coefficient $D(J)=\tan^2(2J)$, implying the dynamical exponent $z=2$.  On the filtering-with-SWAP side, this diffusive regime corresponds to $q\ll q_{\rm EP}(J)$ in Fig.~\ref{fig:phase_diagram}.  Numerical results further support the one-magnon descendants as the slowest nonstationary modes throughout the parameter interval, and we establish this ordering analytically near both unitary endpoints at fixed finite size. Note that the diffusive behavior also has a classical analogue. In the spin-configuration basis, the projected local gate has the same matrix structure as a symmetric exclusion process with alternating bonds and exchange probability $\sin^2(2J)$~\cite{Kandel1990,SchutzSandow1994}.
Here, however, the gate acts on coherent quantum amplitudes rather than classical probabilities.

Near the SWAP point, the relevant competition is more directly expressed in terms of real-space time scales. At $J=\pi/4$, the brickwork SWAP network transports spin configurations ballistically and produces finite-size recurrences on a time scale of order $L$. Moving slightly away from this point introduces weak singlet filtering characterized by $\kappa(J)\simeq8(\pi/4-J)^2$. The one-magnon oscillation frequencies approach the ballistic dispersion $\omega_q \simeq 2q$ as $J\to\pi/4$, while their descendants become the slowest nonstationary many-body modes with the exact amplitude decay rate $\Gamma (J)=\kappa(J)$. The competition between oscillation on the scale $L$ and damping on the scale $\kappa^{-1}$ is therefore characterized by the dimensionless parameter $\kappa L$, which distinguishes relaxation-dominated from oscillation-dominated dynamics. This many-body dynamical crossover, $\kp L \sim 1$, is indicated by the dashed curve in Fig.~\ref{fig:phase_diagram}. For $\kappa L\gg1$, filtering substantially damps the evolving state before an oscillation can develop, leading to relaxation-dominated dynamics. For $\kappa L\lesssim1$, the SWAP-induced trajectories recur before being
strongly attenuated, and oscillatory dynamics become prominent. This finite-size crossover $\kp L$, which compares the many-body relaxation and oscillation time scales, is distinct from the exceptional-point boundary $q_{\rm EP}(J)$ of the one-magnon spectrum.

We connect these spectral and real-space descriptions to exact diagonalization (ED) and matrix-product-state (MPS) dynamics through the Dicke fidelity, spin correlations, and half-chain entanglement entropy. Together, our results establish the Gutzwiller circuit as a Hubbard-inspired setting in which single occupancy is enforced stroboscopically by projection, selecting an entangled Dicke-state attractor whose relaxation is governed by the interplay of singlet filtering, diffusion, exceptional-point physics, and SWAP-induced recurrences.

The remainder of this paper is organized as follows. In Sec.~\ref{sec:protocol}, we introduce the Gutzwiller circuit, derive its local projected gates, and establish the exact factorization of the Floquet operator for even open chains. In Sec.~\ref{sec:dicke-state}, we identify the Dicke state as the unique nondecaying state in each fixed-magnetization sector and introduce the Dicke fidelity, connected spin correlations, and entanglement entropy as dynamical observables. In Sec.~\ref{sec:spectrum}, we analyze the Floquet spectrum using global SU(2) symmetry and exact one-magnon solutions, including their descendants and mode-dependent exceptional points. In Sec.~\ref{sec:diffusion}, we investigate filtering relaxation from the initial N\'eel state both analytically and numerically, derive the diffusion coefficient in the long-wavelength limit, and examine the many-body dynamics. In Sec.~\ref{sec:swap}, we study SWAP-induced state recurrences and the finite-size crossover from relaxation-dominated to oscillation-dominated dynamics. We conclude in Sec.~\ref{sec:conclusion}, with additional derivations and numerical details presented in the appendices.

\section{One-dimensional Gutzwiller circuit}
\label{sec:protocol}

In this section, we construct the Gutzwiller circuit from spin-conserving fermionic hopping followed by Gutzwiller
projection onto single occupancy at every site. We first introduce its two-row qubit representation and define the nonunitary Floquet operator. We then derive the projected two-site gate, showing how fermionic statistics lead
to singlet filtering and spin SWAP dynamics. Finally, we establish the exact factorization of the Floquet operator into alternating layers of local projected gates for even open chains, providing the effective spin-chain description used throughout this work.

\subsection{Circuit structure and Floquet operator}
\label{sec:model}

\begin{figure}
 \centering
 \includegraphics[width=1.0\linewidth]{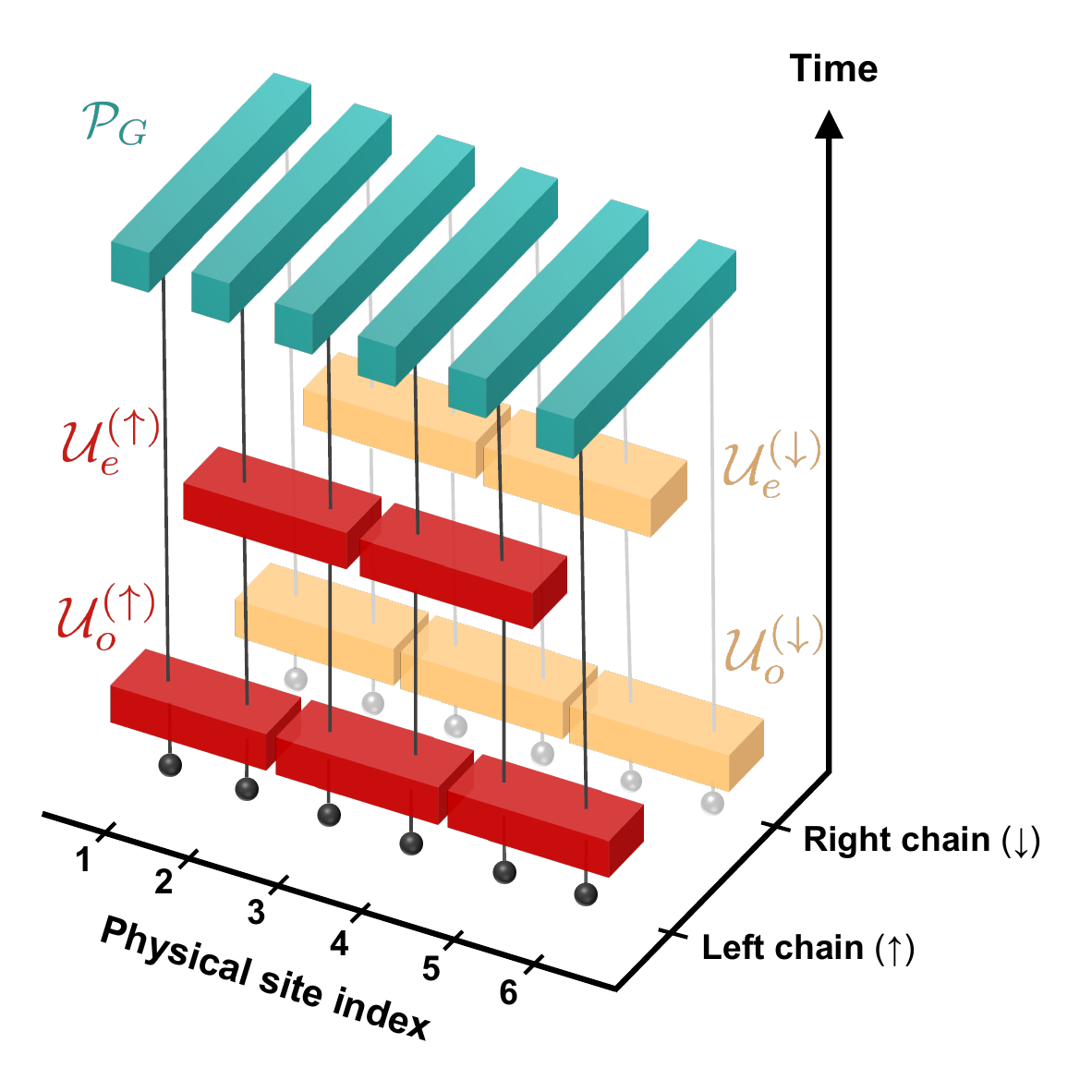}
 \caption{Structure of the Gutzwiller circuit.
Each physical site is represented by two qubits encoding the
spin-$\uparrow$ and spin-$\downarrow$ occupations. Odd- and even-bond
hopping layers, $\calU_o^{(\sigma)}$ and $\calU_e^{(\sigma)}$, are applied
in a brickwork sequence, followed by Gutzwiller projection
$\calP_G=\prod_j p_j$ onto single occupancy. 
}
 \label{fig:circuit_structure}
\end{figure}

The Gutzwiller circuit illustrated in Fig.~\ref{fig:circuit_structure}
consists of two parallel qubit chains representing the occupations of
the spin-up (left) and spin-down (right) orbitals of an open chain of
$L$ physical sites. Throughout this work, we consider even $L$. Each
physical site $j=1,\ldots,L$ is represented by a pair of qubits, with
the local occupation correspondence
\begin{equation}
\begin{aligned}
&\ket{0}_j^{(\up)}\ket{0}_j^{(\dw)}
\Longleftrightarrow \ket{\mathrm{vac}}_j,\quad
\ket{1}_j^{(\up)}\ket{0}_j^{(\dw)}
\Longleftrightarrow \ket{\up}_j,\\
&\ket{0}_j^{(\up)}\ket{1}_j^{(\dw)}
\Longleftrightarrow \ket{\dw}_j,\quad
\ket{1}_j^{(\up)}\ket{1}_j^{(\dw)}
\Longleftrightarrow \ket{\up\dw}_j.
\end{aligned}
\end{equation}
Thus, the $2L$ qubits retain the four-dimensional local Fock space of
a spinful fermionic site. This correspondence specifies the local
occupations, while the phases of many-body Fock states depend on the
fermionic ordering convention discussed in App.~\ref{App:fermion_ordering}.

The kinetic evolution acts along the two spin-resolved chains through
a brickwork sequence of number-conserving two-qubit gates. On the
$\sigma$ chain ($\sigma=\up,\dw$), the elementary hopping gate is
\begin{equation}
U^{(\sigma)}_{j,j+1}(J)=e^{-iH^{(\sigma)}_{j,j+1}(J)},
\label{eq:row-unitary}
\end{equation}
where we set $\hbar=1$ and the duration of each hopping pulse to unity.
The generator is of the XY form,
\begin{equation}
H^{(\sigma)}_{j,j+1}(J)=J\left(
X_{j,\sigma}X_{j+1,\sigma}+Y_{j,\sigma}Y_{j+1,\sigma}
\right),
\end{equation}
with $X$ and $Y$ denoting Pauli matrices acting on occupation qubits,
rather than on physical spins.

Let $\mathcal B_o=\{1,3,\ldots,L-1\}$ and
$\mathcal B_e=\{2,4,\ldots,L-2\}$ denote the starting sites of the odd
and even bonds, respectively. The hopping layer on chain $\sigma$ is
$\calU_p^{(\sigma)}(J)=\prod_{j\in\mathcal B_p}U^{(\sigma)}_{j,j+1}(J)$,
where $p=o,e$. The Jordan--Wigner transformation relates the two-row
qubit circuit to a spinful fermionic hopping layer,
\begin{equation}
\calU_p=\prod_{j\in\mathcal B_p}
\exp\left[-i2J\sum_{\sigma}
\left(c_{j,\sigma}^{\dagger}c^{\phantom{\dg}}_{j+1,\sigma}+\mathrm{H.c.}\right)\right],
\label{eq:fermionic-layer}
\end{equation}
where $c_{j,\sigma}^{\dagger}$ creates a fermion of spin $\sigma$
at site $j$. In the standard spin-major Jordan--Wigner representation,
$\calU_p$ is represented by the product
$\calU_p^{(\up)}(J)\,\calU_p^{(\dw)}(J)$.
The unitary part of a Floquet period is $\calU_F=\calU_e\calU_o$,
with the odd layer acting first. We use $U$ for local gates and
$\calU$ for full-chain unitary layers or periods.

A complete Floquet period consists of the hopping evolution followed
by Gutzwiller projection onto single occupancy at every site,
\begin{equation}
\mathcal M=\calP_G\calU_F,\qquad
\calP_G=\prod_{j=1}^L p_j,
\label{eq:floquet-map}
\end{equation}
where $p_j=\ket{10}_j\bra{10}+\ket{01}_j\bra{01}$ in occupation-qubit
coordinates. The nonunitary operator $\mathcal M$ can be viewed as a
Kraus operator associated with the postselected outcome in which every
site is singly occupied at the end of a Floquet period~\cite{Kraus1971}.
Its repeated application thus describes a conditioned quantum trajectory.
For a normalized initial state satisfying
$\calP_G\ket{\psi_0}=\ket{\psi_0}$, the normalized state after $t$ periods is
\begin{equation}
\ket{\psi_t}=\frac{\mathcal M^t\ket{\psi_0}}
{\bigl\|\mathcal M^t\ket{\psi_0}\bigr\|},
\label{eq:conditioned-evolution}
\end{equation}
provided that the denominator is nonzero. Here $t$ is an integer
period count.

Let $n_j^{(\sigma)}\in\{0,1\}$ denote the occupation of the
spin-$\sigma$ orbital at site $j$ in the occupation basis
of Eq.~(1), with $\sigma=\uparrow,\downarrow$. Within the singly occupied subspace, the occupation numbers satisfy $n_j^{(\up)}+n_j^{(\dw)}=1$, leaving one physical spin-$1/2$ degree of freedom per site.
Since the hopping conserves the number of fermions of each species,
the singly occupied dynamics takes place in a sector with
$N=\sum_{j=1}^L n_j^{(\up)}$ up spins and $L-N$ down spins. We define the
physical spin operators $\mathbf S_j=\boldsymbol\sigma_j/2$, so that
$S^z_{\mathrm{tot}}=N-L/2$. Unless otherwise stated, the many-body dynamics
considered below are initialized in the N\'eel product state
$\ket{\psi_0}=\ket{\up\dw\cdots\up\dw}$, corresponding to the
zero-magnetization sector with $N=L/2$.

\subsection{Projected two-site gate: singlet filtering and SWAP}
\label{sec:local-gate}

Here we derive the effective Floquet operator on a single bond connecting sites $1$ and $2$. The spin-independent hopping Hamiltonian and its unitary evolution are
\begin{equation}
\label{eq:two-site-hopping}
H_{1,2} = 2J\sum_{\sigma}
\left(
c_{1\sigma}^{\dagger}c_{2\sigma}^{\phantom{\dg}}
+
c_{2\sigma}^{\dagger}c_{1\sigma}^{\phantom{\dg}}
\right),
\quad
U_{1,2}=e^{-i H_{1,2}}.
\end{equation}

Starting from one fermion per site, particle-number conservation restricts the unitary dynamics to the six-dimensional two-fermion subspace. In addition to the four singly occupied states, this subspace also contains the
doublon--holon configurations
{
\begin{equation}
\label{eq:two-site-doublon-states}
\begin{aligned}
\ket{d_1}=c_{1\uparrow}^{\dagger}c_{1\downarrow}^{\dagger}
\lvert\mathrm{vac}\rangle, \qquad \ket{d_2}=
c_{2\uparrow}^{\dagger}c_{2\downarrow}^{\dagger}
\lvert\mathrm{vac}\rangle.
\end{aligned}
\end{equation}
}
It is convenient to introduce the physical triplet and singlet states,
\begin{equation}
\label{eq:two-site-singlet-triplet}
\begin{aligned}
\lvert t_+\rangle
&=
\lvert\uparrow,\uparrow\rangle,
&
\lvert t_-\rangle
&=
\lvert\downarrow,\downarrow\rangle,
\\
\lvert t_0\rangle
&=
\frac{
\lvert\uparrow,\downarrow\rangle
+
\lvert\downarrow,\uparrow\rangle
}{\sqrt{2}},
&
\lvert s\rangle
&=
\frac{
\lvert\uparrow,\downarrow\rangle
-
\lvert\downarrow,\uparrow\rangle
}{\sqrt{2}},
\end{aligned}
\end{equation}
and the symmetric and antisymmetric doublon combinations,
\begin{equation}
\label{eq:two-site-doublon-combinations}
\ket{d_{\pm}} = \frac{\ket{d_1}\pm\ket{d_2}}{\sqrt{2}}.
\end{equation}

The distinction between the singlet and triplet channels follows directly from fermionic statistics. {The fully polarized triplets are Pauli-blocked, while fermionic anticommutation gives opposite signs to the hopping amplitudes originating from $\ket{\up,\dw}$ and $\ket{\dw,\up}$. These amplitudes therefore interfere destructively for $\ket{t_0}$ but constructively for $\ket{s}$.} Consequently, $H_{1,2}\ket{t_m}=0$ for $m=+,0,-$, and the only nontrivial dynamics occurs in the subspace spanned by $\ket{s}$ and $\ket{d_{+}}$, where $H_{1,2}\ket{s}=4J\ket{d_{+}}$ and $H_{1,2}\ket{d_{+}}=4J\ket{s}$. Exponentiating this block gives the exact evolution
\begin{equation}
\label{eq:two-site-exact-unitary}
\begin{aligned}
&U_{1,2}\lvert t_m\rangle = \lvert t_m\rangle,\\
&U_{1,2}\lvert s\rangle=\cos(4J)\lvert s\rangle
-i\sin(4J)\lvert d_+\rangle.
\end{aligned}
\end{equation}

The two-site Gutzwiller projector retains the singly occupied states and removes both doublon--holon configurations. Thus the projected two-site gate $M_{1,2}$ satisfies $M_{1,2}\lvert t_m\rangle=\lvert t_m\rangle$ and $M_{1,2}\lvert s\rangle=\cos(4J)\lvert s\rangle$. Since the triplet and singlet states form a complete basis of the projected two-spin Hilbert space, the gate has the exact operator representation
\begin{equation}\label{eq:projected-gate}
M_{1,2}=P_{1,2}^t+\cos(4J)\,P_{1,2}^s,
\end{equation}
where $P_{1,2}^t$ and $P_{1,2}^s$ are the projectors onto the triplet and singlet subspaces and $P_{1,2}^t+P_{1,2}^s=I_{1,2}$. {Although $M_{1,2}$ is not generally a projector, it is a valid Kraus operator for the postselected two-site evolution, satisfying $M_{1,2}^\dg M^{\phantom{\dg}}_{1,2}=P_{1,2}^t+\cos^2(4J)P_{1,2}^s\leq I^{\phantom{\dg}}_{1,2}$. This implies $\langle\psi|M_{1,2}^\dagger M_{1,2}^{\phantom{\dg}}|\psi\rangle\leq 1$ for any normalized two-spin state $|\psi\rangle$.} The projected gate leaves every triplet component unchanged, whereas the singlet retains only its return amplitude $\cos(4J)$ after coherent evolution into the doublon--holon sector.
Equivalently, we can define the physical spin-SWAP operator $\Sigma_{1,2}=P_{1,2}^t-P_{1,2}^s$ that makes $\Sigma_{1,2}\lvert\alpha,\beta\rangle=\lvert\beta,\alpha\rangle$, such that we can rewrite $M_{1,2}$ as
\begin{equation}
\label{eq:two-site-swap-form}
M_{1,2}= c^2I_{1,2}+s^2\Sigma_{1,2}, \quad c \equiv \cos(2J), \quad s \equiv \sin(2J).
\end{equation}

Another useful parametrization is by noting that
\begin{align}
\begin{split}
&e^{-\kp P_{1,2}^s} = P_{1,2}^t+e^{-\kp}P_{1,2}^s,\\
&\Sigma_{1,2}\,e^{-\kp P_{1,2}^s} = P_{1,2}^t - e^{-\kp}P_{1,2}^s,
\end{split}
\end{align}
where $\kappa=-\ln|\cos(4J)|>0$ is finite for $0<J<\pi/4$ except for $J=\pi/8$, where $\kp$ diverges and the gate operator reduces to a triplet projector. The two open intervals admit the exact local factorizations
\begin{align}\label{eq:projected_gate_regimes}
M_{1,2} = \begin{cases} e^{-\kp P_{1,2}^s}, & 0<J<\frac{\pi}{8}\\
\Sigma_{1,2}\, e^{-\kp P_{1,2}^s}, & \frac{\pi}{8} < J < \frac{\pi}{4}
\end{cases} ,
\end{align}
and we call the former interval \textit{pure filtering regime} and the latter \textit{filtering-with-SWAP regime} based on this local-gate expression. In addition, there are three special points for the whole closed interval of interest:
\begin{align}\label{eq:projected_gate_points}
M_{1,2} = \begin{cases} I_{1,2}, & J = 0\\
P_{1,2}^t, & J = \frac{\pi}{8}\\
\Sigma_{1,2}, & J = \frac{\pi}{4}
\end{cases}.
\end{align}
At $J = 0$, the \textit{identity point}, the local gate does nothing on the input state and is a trivial unitary point. At $J = \pi/4$, the \textit{SWAP point}, the local gate performs only the physical spin SWAP on the input state, leading to a nontrivial unitary dynamics. At $J=\pi/8$, the local gate reduces to the triplet projector and annihilates all the singlet components of the input state, such that we call it the \textit{triplet point}. This point separates the pure filtering regime from the filtering-with-SWAP regime at the level of local gates.


\subsection{Exact open-chain factorization}
\label{sec:factorization}

\begin{figure*}
 \centering
 \includegraphics[width=1.0\linewidth]{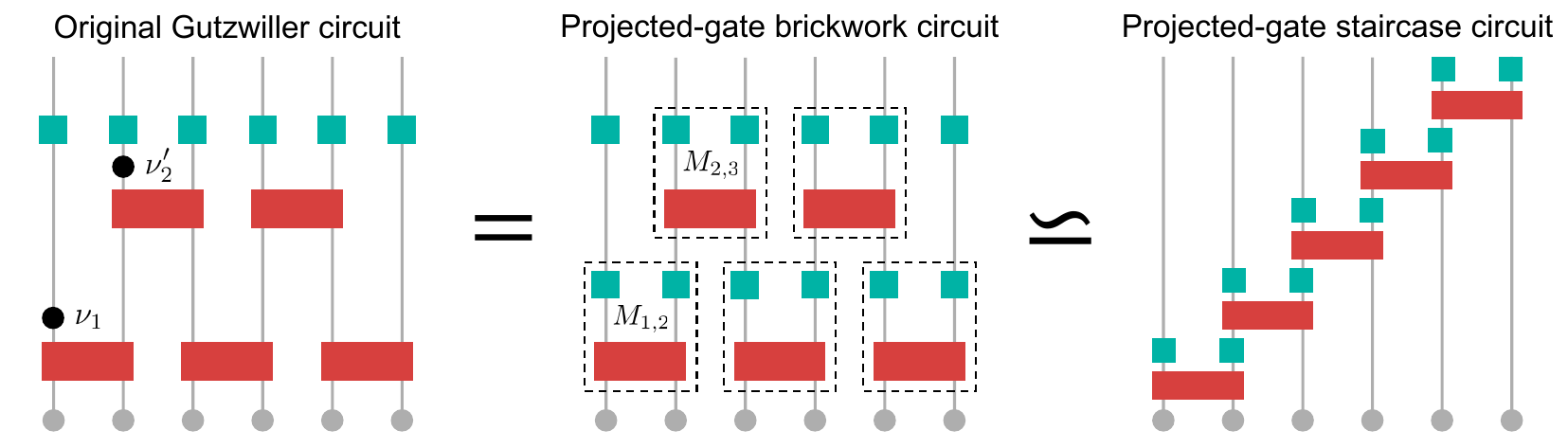}
 \caption{ {Exact equivalence and spectral correspondence of different circuit configurations. Red rectangles represent two-site unitary gates, while cyan squares denote local Gutzwiller projectors enforcing single occupancy. The black circles denote the site occupations after the odd unitary layer ($\nu_j$) and the even unitary layer ($\nu_j'$), as discussed in Sec.~\ref{sec:factorization}. For open boundary conditions, inserting an additional Gutzwiller-projection layer between the two unitary layers leaves the overall Floquet evolution unchanged. The resulting circuit has a brickwork configuration in terms of local projected gates, $M_{j,j+1}$, denoted by dashed boxes. 
In Sec.~\ref{sec:descendants}, we use the property that this brickwork circuit is isospectral to the staircase configuration, consisting of sequential local projected gates. The spectral equivalence, denoted by $\simeq$, preserves the eigenvalues but does not imply equality of the Floquet operators.} }
 \label{fig:circuit_transformation}
\end{figure*}

We now show that, for an open-boundary circuit, inserting an additional Gutzwiller projection between the odd and even layers leaves the projected evolution unchanged. This exact circuit equivalence is illustrated as the first equality in Fig.~\ref{fig:circuit_transformation}.
The proof relies only on local particle-number conservation. 
{Let $\nu_j,\nu_j'\in\{0,1,2\}$ denote the total occupations of physical site $j$ in configurations immediately after the odd and even layers, respectively. Each is the sum of the two orbital occupations,
$n_j^{(\up)}+n_j^{(\dw)}$, evaluated in the corresponding
configuration. Since the initial state is singly occupied and the odd layer conserves particle number on each odd bond, we have $\nu_{2r-1}+\nu_{2r}=2$. Although the subsequent even layer can redistribute particles within each even bond, it conserves the total occupation, so that
$\nu'_{2r}+\nu'_{2r+1}=\nu_{2r}+\nu_{2r+1}$. For a configuration to contribute to the final singly occupied subspace, the final occupations must satisfy
$\nu_j'=1$ at every site, implying $\nu_{2r}+\nu_{2r+1}=2$. 
Furthermore, the even layer leaves sites $1$ and $L$ untouched, so the final projection requires $\nu_1=\nu_L=1$. Starting from $\nu_1=1$, the alternating odd- and even-bond constraints successively enforce $\nu_2=\nu_3=\cdots=\nu_L=1$.}
Therefore, any intermediate doublon--holon configuration
generated by the odd layer has zero amplitude to survive
the final projection:
\begin{equation}
    \mathcal P_G\mathcal U_e
    (I-\mathcal P_G)\mathcal U_o\mathcal P_G=0.
    \label{eq:no_interlayer_return}
\end{equation}
We may therefore insert a Gutzwiller projection between
the two layers without changing the postselected
evolution,
\begin{equation}
    \mathcal M
    =(\mathcal P_G\mathcal U_e\mathcal P_G)
     (\mathcal P_G\mathcal U_o\mathcal P_G)
    \equiv \mathcal M_e\mathcal M_o,
    \label{eq:open-chain-factorization}
\end{equation}
where $\mathcal M_o$ and $\mathcal M_e$ further
factorize into products of projected two-site gates
acting on disjoint bonds:
\begin{equation}\label{eq:even-odd-factorization}
\begin{aligned}
    \mathcal M_o
    &=\mathcal P_G\mathcal U_o\mathcal P_G
    =\prod_{\substack{1\leq j<L\\j\ {\rm odd}}}M_{j,j+1},\\
    \mathcal M_e
    &=\mathcal P_G\mathcal U_e\mathcal P_G
    =\prod_{\substack{1\leq j<L\\j\ {\rm even}}}M_{j,j+1}.
\end{aligned}
\end{equation}
{Here $M_{j,j+1}$ denotes the projected two-spin gate
defined in Eq.~\eqref{eq:projected-gate}, embedded in the
full spin chain by the identity on all other sites.
The factorization is understood within the singly occupied
spin Hilbert space. Gates within each layer commute because
they act on disjoint bonds, while the odd layer acts first
in Eq.~\eqref{eq:open-chain-factorization}.}

Importantly, Eq.~\eqref{eq:no_interlayer_return} rules
out only interlayer processes in which doublon--holon
configurations generated by the odd layer are
subsequently converted back to singly occupied states
by the even layer. It does not eliminate transient
doublon--holon fluctuations within an individual
two-site unitary. In particular, an initial singlet state can undergo excursions into the
doublon--holon sector and return before the gate is
projected. Such processes are retained exactly in
$M_{j,j+1}$, giving rise to the singlet amplitude
$\cos(4J)$, while leaving the triplet
amplitude unchanged. This mechanism is reminiscent of
the virtual charge fluctuations underlying superexchange.
Unlike conventional superexchange, however, it does
not rely on an energetic penalty for double occupancy,
but instead produces a nonunitary projected gate
through coherent hopping followed by Gutzwiller projection.

For the even open chains considered here, the factorization is exact for arbitrary $J$ and in every magnetization sector. Under periodic boundary conditions, the occupation constraints additionally admit two staggered doublon--holon configurations, corresponding to charge winding around the ring in opposite directions. These system-spanning processes require coordinated hopping across every bond, and their contributions are exponentially suppressed as the chain length increases. Thus, although the factorization is not strictly exact for finite periodic chains, it becomes asymptotically exact in the thermodynamic limit.

We conclude with a remark on the relation of our model to Bethe-ansatz integrable systems. The projected gate written as Eq.~\eqref{eq:two-site-swap-form} has the form of the rational $R$-matrix of 
the Heisenberg chain at real spectral parameter. The same $R$-matrix at imaginary spectral parameter underlies the unitary integrable Trotterization of the Heisenberg chain~\cite{Vanicat2018,Ljubotina2019,Aleiner2021}, which has attracted recent experimental attention in the context of gate-based quantum emulation~\cite{Rosenberg2024}. Moreover, in the site-spin $\sigma^z$ basis, the Floquet operator, Eq.~\eqref{eq:even-odd-factorization}, coincides with the transition matrix of the symmetric exclusion process with sublattice-parallel update~\cite{Kandel1990,SchutzSandow1994}, which is known to be integrable~\cite{schutz2001exactly}. A careful translation of results of integrable stochastic systems to the Gutzwiller circuit, including the role of the open boundaries and initial states considered here, is left for future work.

\section{Dicke state and its properties}
\label{sec:dicke-state}

In this section, we identify the long-time attractor of the Gutzwiller circuit and establish the observables used to characterize it. Using the exact projected-gate representation derived in Sec.~\ref{sec:protocol}, we show that the Dicke state is the unique nondecaying state in each fixed-magnetization sector for $0<J<\pi/4$, with a nondecreasing fidelity under the normalized Floquet dynamics. We then derive the exact spin correlations and bipartite entanglement entropy of the Dicke state, which serve as long-time benchmarks for the many-body dynamics discussed in Secs.~\ref{sec:diffusion} and \ref{sec:swap}.

\subsection{Unique nondecaying state and Dicke fidelity}
\label{sec:dicke-convergence}

The exact product representation allows us to identify the nondecaying states directly from the local singlet filtering. For $|\cos(4J)|<1$, each projected two-site gate attenuates the singlet component while leaving the triplet component unchanged.
The orthogonality of the singlet and triplet projectors gives
$M_{j,j+1}^{\dg}M^{\phantom{\dg}}_{j,j+1}=I^{\phantom{\dg}}_{j,j+1}-[1-\cos^2(4J)]P^s_{j,j+1}$.
For an arbitrary physical spin state $|\psi\rangle$, not necessarily normalized, this implies
\begin{equation}
\begin{aligned}
\bigl\|M_{j,j+1}|\psi\rangle\bigr\|^2
=\|\psi\|^2 -[1-\cos^2(4J)]
\bigl\|P^s_{j,j+1}|\psi\rangle\bigr\|^2 .
\end{aligned}
\label{eq:dicke-bond-contraction}
\end{equation}
Thus, for general values of $J$, a two-site gate preserves the norm if its input state has no singlet component on that bond, in which case the gate also leaves the input state unchanged.

Since no gate can increase the norm, the conservation of the norm
over a complete period requires conservation at every
intermediate gate.
Each such gate then leaves the state unchanged, implying that the {nondecaying} state must have no singlet component on any bond:
\begin{equation}
P^s_{j,j+1}|\psi\rangle=0
\quad\Longleftrightarrow\quad
\Sigma_{j,j+1}^{\phantom{s}}|\psi\rangle=|\psi\rangle,
\label{eq:dicke-common-kernel}
\end{equation}
where we use $P^s_{j,j+1}=(I-\Sigma^{\phantom{s}}_{j,j+1})/2$. These conditions require the many-body state to remain
unchanged under every adjacent spin exchange.
Any permutation of the sites along a connected chain can
be implemented by a sequence of such exchanges.
A state satisfying all the local constraints is therefore
invariant under every site permutation.
Within a fixed-$N$ sector, all spin-product configurations
are related by these permutations, so their amplitudes
must be equal. Proper normalization then gives the Dicke state \cite{Dicke1954,Stockton2004, Yu2026}: 
\begin{equation}
|D_L^N\rangle=\binom{L}{N}^{-1/2}
\sum_{|\mathbf{n}|=N}
|\mathbf{n}\rangle.
\label{eq:dicke-state-exact}
\end{equation}
Here $\mathbf{n}=(n_1,\ldots,n_L)$ is a physical spin  configuration, with $n_j=1$ for spin up and $n_j=0$ for
spin down, and $|\mathbf{n}|=\sum_j n_j$. 
{Within the singly occupied subspace, $n_j=n_j^{(\up)}=1-n_j^{(\dw)}$, so $N=|\mathbf n|$.}
The states with $N=0,\ldots,L$ span the maximal-spin
multiplet $S=S_{\max}\equiv L/2$, with magnetization
$S^z_{\mathrm{tot}}=N-L/2$.
Thus there is one nondecaying state in each fixed-$N$ sector, which is the Dicke state. Every state not proportional to the Dicke state
loses norm over a Floquet period when $|\cos(4J)|<1$.

Every two-site gate leaves the Dicke state unchanged.  Since the local
gates are Hermitian, the same holds for the corresponding bra.
Therefore, the full Floquet operator satisfies
\begin{equation}
\mathcal{M}\ket{D_L^N}=\ket{D_L^N},
\qquad
\bra{D_L^N}\mathcal{M}=\bra{D_L^N},
\label{eq:dicke-left-right}
\end{equation}
{so that the Dicke state is both a right and left eigenstate of $\mathcal{M}$ with eigenvalue one and remains invariant under each Floquet period.}
Moreover, any component orthogonal to the Dicke state remains orthogonal under the evolution:
\begin{equation}
\braket{D_L^N}{\psi_\perp}=0
\quad\Longrightarrow\quad
\matrixel{D_L^N}{\calM^t}{\psi_\perp}=0 ,
\label{eq:dicke-orthogonal-invariant}
\end{equation}
where $t$ is the number of Floquet periods.

For $0<J<\pi/4$, Eq.~\eqref{eq:dicke-bond-contraction} shows that
every bond gate is strictly norm-decreasing unless the state has no
singlet component on that bond.  Therefore, every nonzero state orthogonal to
$|D_L^N\rangle$ undergoes strict norm loss over one Floquet period.
At finite $L$, this strict contraction is uniform on the normalized
orthogonal subspace, and therefore
\begin{equation}
\lim_{t\rightarrow\infty}
\mathcal{M}^t|\psi_\perp\rangle=0 .
\label{eq:dicke-orthogonal-decay}
\end{equation}

Now write a normalized initial state as
\begin{equation}
|\psi_0\rangle
=
c_D|D_L^N\rangle
+
c_\perp|\psi_\perp\rangle,
\qquad
|c_D|^2+|c_\perp|^2=1,
\label{eq:state_decomposition}
\end{equation}
where
$c_D=\langle D_L^N|\psi_0\rangle$ and
$|\psi_\perp\rangle$ is normalized and orthogonal to
$|D_L^N\rangle$.  After $t$ Floquet periods, the unnormalized state is
\begin{equation}
\mathcal{M}^t|\psi_0\rangle
=
c_D|D_L^N\rangle
+
c_\perp\mathcal{M}^t|\psi_\perp\rangle .
\label{eq:dicke-evolved-decomposition}
\end{equation}
For $c_D\neq0$, Eq.~\eqref{eq:dicke-orthogonal-decay} then implies that
the normalized postselected state converges to the Dicke state up to
the overall phase of $c_D$.

This convergence holds throughout $0<J<\pi/4$, including the triplet
point $J=\pi/8$.  The argument does not depend on whether the
nonstationary spectrum is real or complex; complex eigenvalues can
modify the transient dynamics but not the asymptotic convergence.
At the endpoints $J=0$ and $J=\pi/4$, the projected two-site gates reduce to the identity and SWAP, respectively, and the norm contraction is no longer strict. The Dicke states remain exact fixed states, but convergence from a generic initial state is then not guaranteed.

The same decomposition gives the Dicke fidelity of the normalized
postselected state.  Since the two components in
Eq.~\eqref{eq:dicke-evolved-decomposition} remain orthogonal,
\begin{equation}
F_D(t) \equiv |\langle D_L^N|\psi_t\rangle|^2 = \frac{|c_D|^2}{ |c_D|^2
+ |c_\perp|^2 \bigl\|\mathcal{M}^t|\psi_\perp\rangle\bigr\|^2
},
\label{eq:fidelity-general}
\end{equation}
and every two-site gate is norm nonincreasing, we obtain
\begin{equation}
\bigl\|\mathcal{M}^{t+1}|\psi_\perp\rangle\bigr\|
\leq
\bigl\|\mathcal{M}^{t}|\psi_\perp\rangle\bigr\|,
\qquad
F_D(t+1)\geq F_D(t).
\label{eq:fidelity-monotonicity}
\end{equation}
Thus the fidelity increases monotonically, although its rate of
increase need not be uniform.  In particular, ballistic recurrence
can modulate this rate without producing downward oscillations of
$F_D(t)$, as discussed in Sec.~\ref{sec:swap-observables}.

\subsection{Correlations and entanglement of the Dicke state}
\label{sec:dicke-observables}

\begin{figure}
 \centering
 \includegraphics[width=1.0\linewidth]{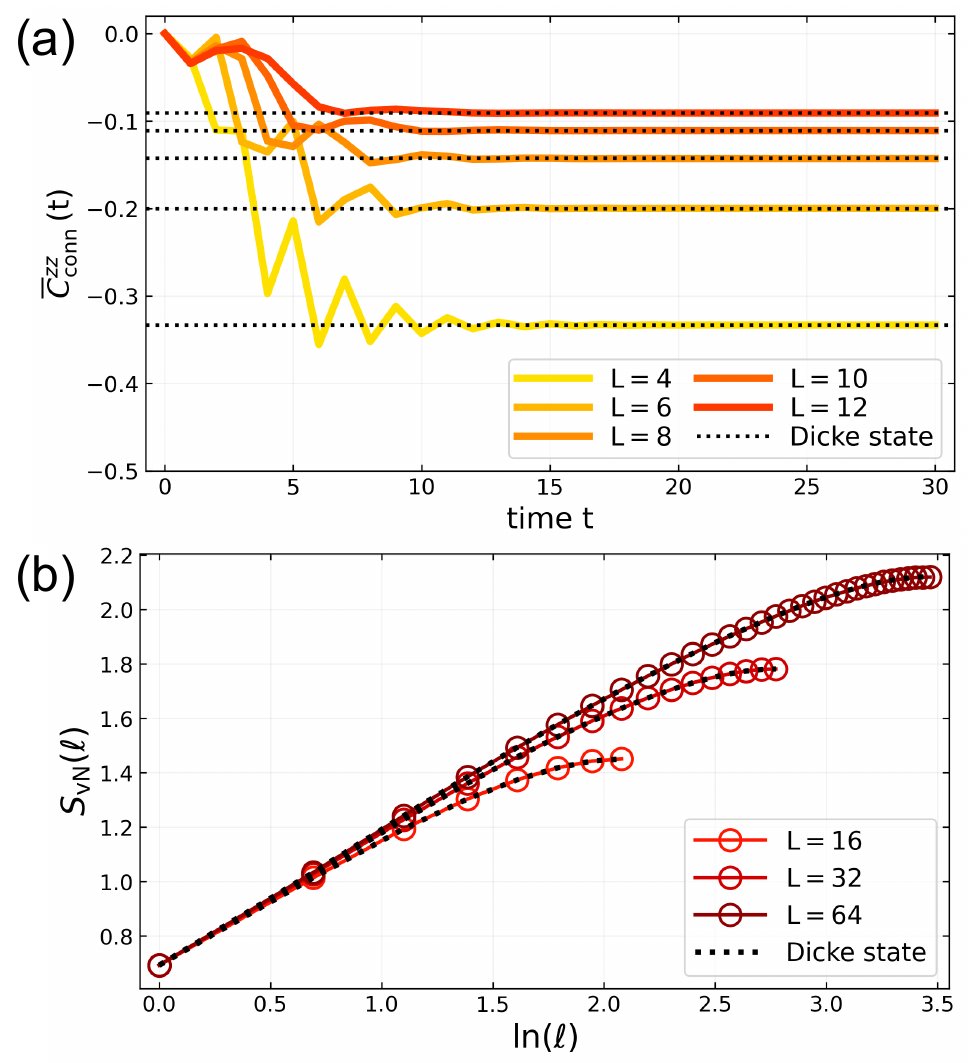}
 \caption{Long-time connected spin correlation and entanglement entropy. (a) Spin correlation function is averaged over all nearest-neighbor pairs and calculated by exact diagonalization. The long-time values saturate to the Dicke-state correlation, Eq.~\eqref{eq:dicke-correlator}. (b) Entanglement entropy as a function of bipartition size $\ell$, calculated from MPS time evolution at $t = 200$. The finite-size result is consistent with the Dicke-state entanglement entropy, Eq.~\eqref{eq:dicke-schmidt-entropy}. All numerical results are calculated with $J = 0.6$.}
 \label{fig:Dicke_state}
\end{figure}

The Dicke state fixes the long-time correlation and entanglement benchmarks. We define the unconnected and connected spin correlation functions as
\begin{equation}
\begin{aligned}
\widetilde{C}^{zz}_{jk}=\langle\sigma_j^z\sigma_k^z\rangle,
\qquad C^{zz}_{jk}
=\widetilde C^{zz}_{jk}-\langle\sigma_j^z\rangle\langle\sigma_k^z\rangle.
\end{aligned}
\label{eq:correlation-definition}
\end{equation}
In a Dicke state, fixed magnetization and permutation symmetry imply
\begin{equation}
C^{zz}_{j\ne k}
=-\frac{4N(L-N)}{L^2(L-1)}.
\label{eq:dicke-correlator}
\end{equation}
For $N=L/2$, the local magnetization vanishes and hence
\begin{equation}
C^{zz}_{j\ne k}= \widetilde C^{zz}_{j\ne k}=-\frac{1}{L-1} .
\label{eq:dicke-correlator-zero}
\end{equation}
Note that the equality of connected and unconnected correlations originates from the zero-magnetization Dicke state, while fixed total magnetization alone does not force every local magnetization to vanish during a N\'eel trajectory.

For a bipartition containing $\ell$ sites in subsystem $A$, the Schmidt weights and von-Neumann entanglement entropy are
\begin{equation}
p_n=\frac{\binom{\ell}{n}\binom{L-\ell}{N-n}}{\binom{L}{N}},
\qquad
S_{\rm vN}(\ell)=-\sum_{n=n_-}^{n_+}p_n\ln p_n ,
\label{eq:dicke-schmidt-entropy}
\end{equation}
where $n_-=\max(0,N-L+\ell)$ and $n_+=\min(\ell,N)$. 
In the zero-magnetization sector at the half-chain cut,
these exact finite-size weights give
$S_{\mathrm{vN}}(L/2)=\frac{1}{2}\ln L+O(1)$.
This logarithmic violation of the entanglement area law
is characteristic of the fixed-magnetization ground states
of the ferromagnetic Heisenberg chain
\cite{Popkov2005, Popkov2005_2,CastroAlvaredo2012}.
Unlike the logarithmic scaling in conformally invariant
critical systems, it originates from collective
magnetization fluctuations in the permutation-symmetric
Dicke state.

As shown in Fig.~\ref{fig:Dicke_state}, the connected spin correlation and entanglement entropy converge to their exact Dicke-state values at long times, providing further confirmation that the Dicke state is the asymptotic attractor of the Gutzwiller circuit.

\section{Floquet spectrum and the exact solutions of the one-magnon sector}
\label{sec:spectrum}

In this section, we study the one-period Floquet spectrum both analytically and numerically. We first use the SU(2) symmetry to show that the exact spectrum of the one-magnon sector is inherited by other total magnetization sectors with $1 \leq N \leq L-1$, including the zero-magnetization sector. This subspace can be solved analytically by using the isospectrality between the brickwork circuit and the staircase circuit, where the latter provides exact solutions for the one-magnon sector. The resulting quadratic equations for the Floquet eigenvalues predict the exceptional points for a given eigenmode, which can be verified numerically by exact diagonalizations. This Floquet spectrum determines the decay rate of the eigenmodes during the nonunitary evolution, and the one-magnon-descendant subspace exhibits the smallest decay rate across the whole parameter range, indicating its dominance in the long-time many-body dynamics.

\subsection{SU(2) descendants and exact solutions}
\label{sec:descendants}

\begin{figure*}
 \centering
 \includegraphics[width=1.0\linewidth]{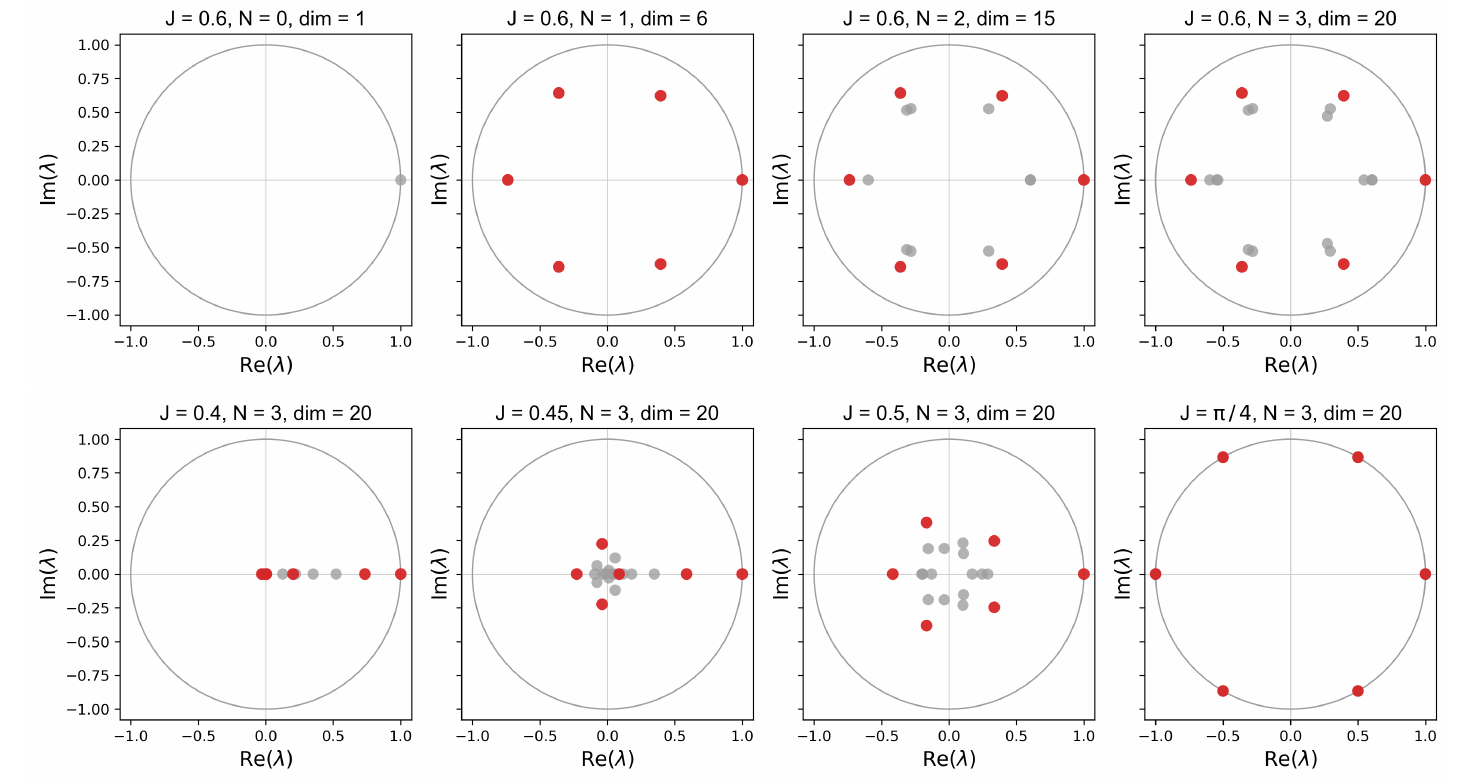}
 \caption{$L = 6$ Floquet spectrum from exact diagonalization (ED). Upper panels: Fixed $J = 0.6$ and different total magnetization sectors. $N = 1$ and $N = 3$ correspond to the one-magnon sector and zero-magnetization sector. The dimension of each sector is $\binom{L}{N}$. The red dots represent the spectrum inherited from the one-magnon sector, including the Dicke eigenvalue, while the gray dots represent other modes. Lower panels: Fixed $N = 3$ sector and different $J$ values. The one-magnon exceptional points are $J_{\rm EP}(q_2) \approx 0.4107$ and $J_{\rm EP}(q_1) \approx 0.4777$, calculated by Eq.~\eqref{eq:one_magnon_EP}. The last subfigure shows $J = \pi/4$, the SWAP point.}
 \label{fig:sector-spectra}
\end{figure*}

Global SU(2) symmetry shows that every magnetization sector with $1\leq N\leq L-1$ contains a family of eigenstates that inherit the Floquet spectrum of the one-magnon sector, $N = 1$. We refer to these states as \emph{one-magnon descendants}. Their presence in other magnetization
sectors, including the zero-magnetization sector $N=L/2$ for even
$L$, provides an exact spectral connection to the analytically
solvable one-magnon problem. This connection also motivates using
one-magnon physics to understand relaxation beyond the one-magnon
sector. In particular, if the descendants have the largest nonstationary eigenvalue modulus, they provide the slowest-decaying modes and can govern long-time relaxation.

The singlet and triplet projectors are invariant under simultaneous
spin rotations of the two sites. Every projected two-site gate therefore
commutes with the total physical spin, and so does their product:
\begin{equation}
[\mathcal M,S^a_{\rm tot}]=0, \qquad S^a_{\rm tot}=\sum_{j=1}^{L}S^a_j, \quad a=x,y,z.
\label{eq:floquet_su2_symmetry}
\end{equation}
This symmetry relates Floquet eigenstates in different magnetization sectors even under the nonunitary evolution. 

In our convention, the one-magnon sector contains one up spin and has
$S^z_{\rm tot}=1-L/2$. The allowed total-spin quantum numbers are
therefore only $S=L/2$ and $S=L/2-1$. The maximal-spin component is the
uniform Dicke state, while its $(L-1)$-dimensional orthogonal
complement has $S=L/2-1$. Let $|\phi_\alpha^{(1)}\rangle$ be a
normalized right eigenstate of the brickwork operator in this
orthogonal subspace, with eigenvalue $\lambda_\alpha$. 
Because $S=L/2-1$ and $S^z_{\rm tot}=-S$, $|\phi_\alpha^{(1)}\rangle$ is the lowest-weight representative of its spin multiplet. The label $\alpha$ identifies this one-magnon mode and is retained for the states generated within the same multiplet. Repeated application of
$S^+_{\rm tot}=\sum_j(S^x_j+iS^y_j)$ then generates the nonzero states
\begin{equation}
    |\phi_\alpha^{(N)}\rangle
    =\mathcal N(S^+_{\rm tot})^{N-1}
      |\phi_\alpha^{(1)}\rangle,
    \qquad 1\leq N\leq L-1,
    \label{eq:one_magnon_descendant_states}
\end{equation}
where $\mathcal N$ is the normalization factor. Since
$[\mathcal M,S^+_{\rm tot}]=0$, these states satisfy
\begin{align}\label{eq:descendant_eigenvalues}
\mathcal M|\phi_\alpha^{(N)}\rangle =\mathcal N(S^+_{\rm tot})^{N-1}\mathcal M|\phi_\alpha^{(1)}\rangle =\lambda_\alpha|\phi_\alpha^{(N)}\rangle .
\end{align}
These one-magnon descendants have different magnetizations $S^z_{\rm tot}=N-L/2$, but the same total spin $S=L/2-1$ and the same Floquet eigenvalue. In particular, they occur in the zero-magnetization sector $N=L/2$ for even $L$. The spin-raising map establishes a one-to-one correspondence between the $S=L/2-1$ subspaces of the one-magnon and zero-magnetization sectors. The corresponding Floquet operators are therefore related by a similarity transformation, preserving the eigenvalue spectrum within these subspaces. The uniform one-magnon state instead belongs to the maximal-spin Dicke multiplet, whose states all have eigenvalue $1$. In the fully polarized sectors, $N=0$ and $N=L$, each contains only a stationary Dicke state and no nonuniform descendants.

To determine these inherited eigenvalues, we solve the one-magnon problem in the basis $|j\rangle=|\downarrow\cdots\uparrow_j\cdots\downarrow\rangle$, $j=1,\ldots,L$. We also utilize the property that the brickwork product is isospectral to the staircase product $\mathcal M_{\rm stair}=M_{L-1,L}\cdots M_{1,2}$~\cite{Bensa2021,Znidaric2022,Bensa2023,Duh2024}, which is illustrated in Fig.~\ref{fig:circuit_transformation}. The proof uses only the commutativity of gates sharing no common site, along with the identity $\det(\lambda I-AB)=\det(\lambda I-BA)$ for noncommuting matrices $A$ and $B$, which preserves the characteristic polynomial under cyclic permutations of the entire product. Neither unitarity nor invertibility is required, so the result applies directly to the nonunitary gates considered here. Therefore,
\begin{equation}
\det(\lambda I-\mathcal M) = \det(\lambda I-\mathcal M_{\mathrm{stair}}) .
\end{equation}
Since every gate conserves $S^z_{\rm tot}$, the same argument applies separately within each fixed-magnetization sector. We therefore use the staircase ordering to determine the one-magnon Floquet eigenvalues below. Note that this spectral equivalence does not imply identical eigenvectors since $\calM \neq \calM_{\rm stair}$.

In the one-magnon sector, the uniform state $L^{-1/2}\sum_j|j\rangle$, which is the fully-symmetric Dicke state, has the eigenvalue $\lambda_0=1$. In the interval of interest, $0 < J   < \pi/4$, the remaining nonuniform eigenvalues satisfy the exact spectral equation
\begin{equation}
\lambda_m^2-2A(q_m)\lambda_m+\cos^2(4J)=0,
\label{eq:one_magnon_spectral_equation}
\end{equation}
where $A(q_m) = c^4 + s^4\cos(2q_m)$. 
The same spectral equation arises in the classical symmetric exclusion process with sublattice-parallel updates under periodic boundary conditions ~\cite{Kandel1990,SchutzSandow1994}.
In Eq.~\eqref{eq:one_magnon_spectral_equation}, the independent pairs are labeled by
\begin{equation}
q_m=\frac{m\pi}{L}, \qquad m=1,\ldots,\frac{L}{2}-1,
\label{eq:one_magnon_quantization}
\end{equation}
and their eigenvalues are
\begin{equation}
    \lambda_{m,\pm} = A(q_m)\pm\sqrt{[A(q_m)]^2-\cos^2(4J)}.
    \label{eq:one-magnon-roots}
\end{equation}
For even $L$, an additional real eigenvalue $\lambda_{L/2}=\cos(4J)$
completes the spectrum. Together with the Dicke eigenvalue, these expressions give all $L$ eigenvalues, counting repeated roots with their multiplicities.

In the upper panel of Fig.~\ref{fig:sector-spectra}, the Floquet spectrum in the complex plane is presented at fixed $L = 6$ and $J = 0.6$ with different $N$ sectors. All sectors contain the Dicke state with $\ld_0 = 1$, and all $1\leq N\leq L-1$ sectors contain another mode $\ld_{L/2} = \cos(4J)$ which is on the negative-real axis. The $N=1$ case is the one-magnon sector, and its eigenvalues appear exactly in other sectors with $1 < N < L$, which are the one-magnon descendants marked in red. At this parameter of $J$, all paired one-magnon descendants are complex and have the same modulus $|\cos(4J)|$. This is derived from quadratic equation that $\ld_{m,+}\ld_{m,-} = \cos^2(4J)$ and $\ld_{+} = \ld_{-}^{*}$, such that
\begin{align}
|\ld_{m,+}(J)| = |\ld_{m,-}(J)| = |\cos(4J)|.
\end{align}

\subsection{Exceptional points from one-magnon solutions}
\label{sec:complexification}

The exact one-magnon solution also allows us to determine the values of $J$ at which pairs of real eigenvalues of the full many-body spectrum coalesce and become complex. Before the complexification, both roots are real and still satisfy $\ld_{+}\ld_{-} = \cos^2(4J)$, implying that $|\ld_{+}| > |\cos(4J)|$ and $|\ld_{-}| < |\cos(4J)|$. The threshold of complexification is determined by the discriminant, 
\begin{equation}
    [A(q_m)]^2-\cos^2(4J)
    =
    4s^4\cos^2q_m
    \left(c^4-s^4\sin^2q_m\right),
    \label{eq:one_magnon_discriminant}
\end{equation}
and the complex pair appears when 
\begin{equation}
    \cos^2(2J  )
    <
    \frac{\sin q_m}{1+\sin q_m}.
    \label{eq:one_magnon_complex_condition}
\end{equation}

At the corresponding threshold of complexification,
\begin{equation}\label{eq:one_magnon_EP}
J^{(1)}_{\mathrm{EP}}(q_m) = \frac{1}{2  } \arccos\left( \sqrt{\frac{\sin q_m}{1+\sin q_m}}\right),
\end{equation}
the two eigenvalues coalesce, while the boundary conditions allow only one linearly independent eigenvector. The degeneracy is therefore a second-order exceptional point (EP)~\cite{Heiss2012}, rather than an ordinary degeneracy. The superscript of the threshold indicates the one-magnon sector, $N=1$.

The above formula for $J^{(1)}_{\rm EP}(q_m)$ shows that each mode $q_m$ has its own threshold on the $J$-axis, and the larger $q_m$ tends to become complex first. This is directly demonstrated in Fig.~\ref{fig:sector-spectra} (lower panel), where a $L=6$ system has two exceptional points. At $J = 0.45$, it is larger than $J^{(1)}_{\rm EP}(q_2)$ but smaller than $J^{(1)}_{\rm EP}(q_1)$, such that only the $q_2$ pair becomes complex. At $J = 0.5$, it passes both exceptional points so that both pairs are complex with modulus $|\cos(4J)|$. At $J = \pi/4$, the modulus becomes unity, and all the eigenvalues lie on the unit circle.

For $L > 2$, the first complex pair appears from the largest $q_{m^{*}}$ with $m^{*}=\left\lfloor\frac{L-1}{2}\right\rfloor$. The corresponding threshold is $J^{(1)}_{\rm FEP}(L) = J^{(1)}_{\rm EP}(q_{m^{*}})$, where FEP stands for the first exceptional point. In the thermodynamic limit, we obtain
\begin{align}
 m^{*}\simeq\frac{L}{2},
 \qquad
 q_{m^{*}} \simeq \frac{\pi}{2}, \qquad \lim_{L\to\infty}J^{(1)}_{\rm FEP}(L) = \frac{\pi}{8  }.
\end{align}

Let $J_{\rm FEP}^{(N)}(L)$ denote the onset of complex Floquet eigenvalues in
the sector with $N$ up spins. Here
$J_{\rm FEP}^{(1)}(L)$ is the one-magnon threshold obtained in the preceding analysis. Because its complex eigenvalues also occur among the descendants, no sector with $1\leq N\leq L-1$ can have a later onset than the one-magnon sector. In addition, the positive definiteness of the single-layer projected Floquet operators, $\calM_o$ and $\calM_e$, for $0 \leq J < \pi/8$ implies that $\pi/8$ is also the lower bound for $J_{\rm FEP}^{(N)}(L)$, such that
\begin{equation}
    \lim_{L\to\infty}J_{\rm FEP}^{(N)}(L)  =\frac{\pi}{8}, \qquad 1 \leq N \leq L-1.
\end{equation}

A similar argument applies to the last exceptional point (LEP), where the smallest wave number $q_1$ becomes complex. In this case, the thermodynamic limit implies
\begin{align}\label{eq:one_magnon_LEP}
q_1 \simeq 0, \qquad \lim_{L\to\infty} J^{(1)}_{\rm LEP}(L) = \frac{\pi}{4},
\end{align}
and for the general $N$ sector
\begin{align}
\lim_{L\to\infty} J^{(N)}_{\rm LEP}(L) = \frac{\pi}{4}, \qquad 1 \leq N \leq L-1.
\end{align}

\begin{figure}
 \centering
 \includegraphics[width=1.0\linewidth]{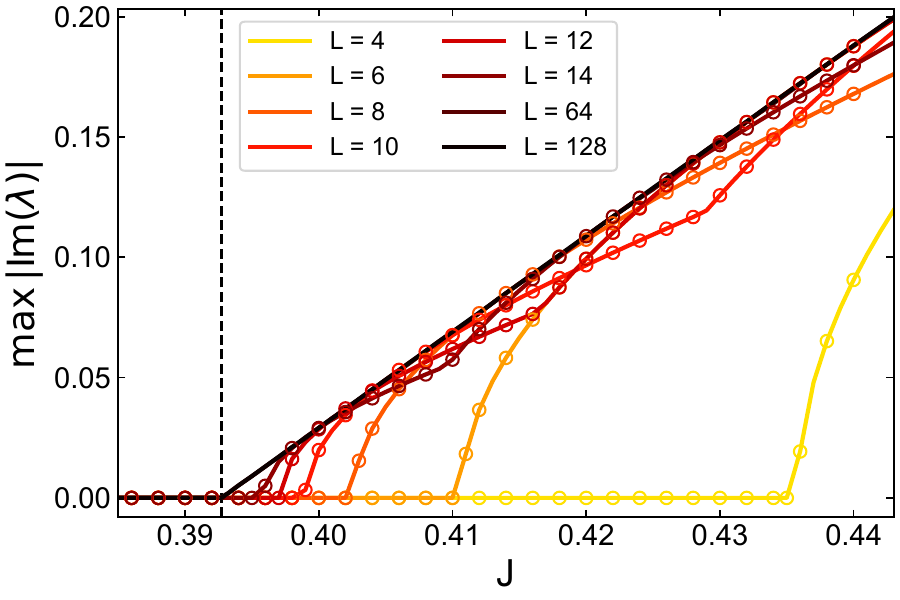}
 \caption{First exceptional point (FEP) as a function of system size $L$. The Floquet eigenvalues are calculated by ED in the one-magnon sector (solid lines) and zero-magnetization sector (open circles). Two additional curves for $L = 64$ and $L = 128$ are calculated only in the one-magnon sector, showing that the first exceptional point is approaching $\pi/8$ (black dashed line) in the large-$L$ limit.}
 \label{fig:first_EP}
\end{figure}

In Fig.~\ref{fig:first_EP}, we show the maximal imaginary part of the eigenvalues around $J = \pi/8$ in both the one-magnon sector (solid lines) and zero-magnetization sector (open circles). For small system sizes, where ED is feasible for zero-magnetization sector, all the data points, including the FEP, are consistent with the one-magnon sector, implying the dominance of the one-magnon descendants in this measure. Since the ED of one-magnon sector can be done for much larger $L$, we further present $L = 64$ and $L = 128$ curves to confirm that the FEP approaches $J = \pi/8$ in the large-$L$ limit.

\subsection{Decay rate of eigenmodes}
\label{sec:slowest}

\begin{figure}
 \centering
 \includegraphics[width=1.0\linewidth]{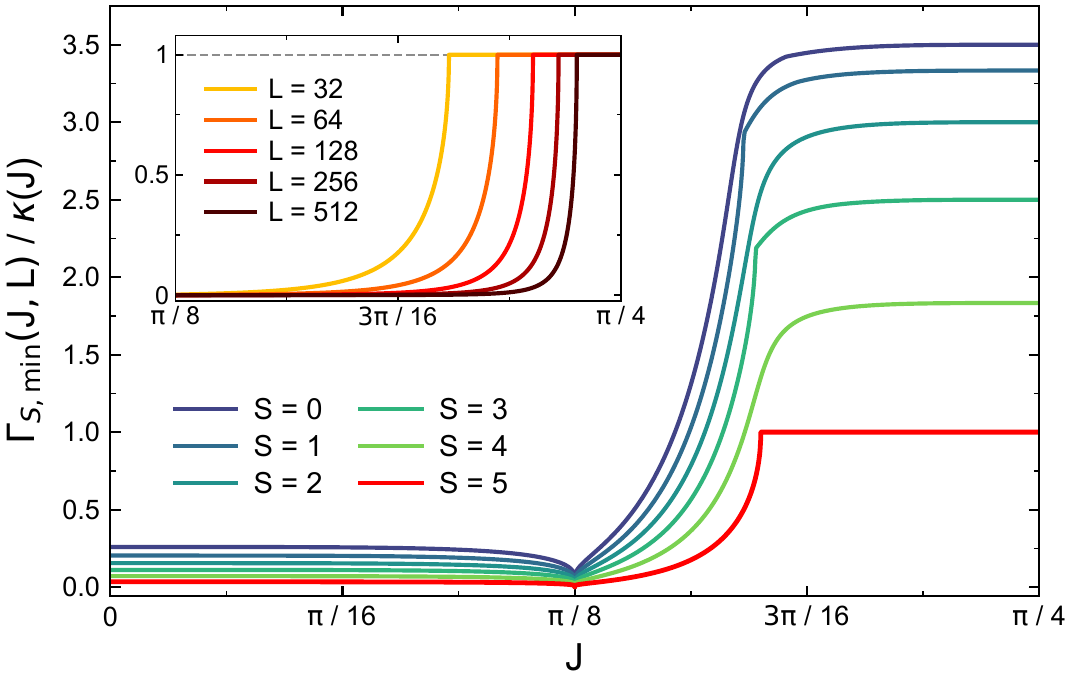}
 \caption{The $\kp$-normalized minimum decay rate. The main panel shows its $J$-dependence for all $S$ except $S = 6$ (Dicke state) for a $L = 12$ system. The decay rate, $\Gamma_{S,\al} = -\ln|\ld_{S,\al}|$, is calculated by ED. Near the two unitary endpoints, $J\ll 1$ and $\delta=\pi/4-J\ll 1$, the normalized decay rates approach finite limiting values, consistent with Eq.~\eqref{eq:Gamma_S_kappa_identity_point} and Eq.~\eqref{eq:Gamma_S_kappa_SWAP_point}, although the unnormalized decay rates vanish at the endpoints. The inset presents only the $S = S_{\rm max}-1$ (one-magnon descendant) branch under various $L$, showing that the last exceptional point (LEP) is moving towards the SWAP point $J = \frac{\pi}{4}$ as $L$ increases.}
 \label{fig:Gamma_min}
\end{figure}

For the nonunitary Floquet operator $\calM$, the modulus of a given complex eigenvalue within the unit circle determines the decay rate of that mode:
\begin{align}
\Gamma(J, L) = -\ln|\ld(J,L)|, \qquad \ld(J,L)\neq 0
\end{align}
In the zero-magnetization sector, we label the mode by its total spin $S_\alpha$ and define the minimum decay rate among all eigenmodes with total spin $S$:
\begin{equation}
\Gamma_{S, \min}(J,L)
\equiv\min_{\alpha:\,S_\alpha=S}\Gamma_\alpha (J, L),
\label{eq:spin-resolved-min-rate}
\end{equation}
In this subset, the Dicke state corresponds to $S=S_{\max}$ and has eigenvalue $1$, implying zero decay rate. The nonstationary spectral gap in decay rates is determined by the minimum in the rest of the multiplets
\begin{equation}
\Gamma_{\rm gap}(J,L)
\equiv\min_{0\leq S<S_{\max}}\Gamma_{S, \min}(J,L).
\label{eq:manybody-decay-gap}
\end{equation}
Based on the numerical results of finite-size systems (see Fig.~\ref{fig:Gamma_min}) and analytical arguments at the regimes near the identity point $J \ll 1$ and near the SWAP point $\dt = \frac{\pi}{4} - J \ll 1$ (see Sec.~\ref{sec:weak-coupling} and \ref{sec:swap-filtering}), the slowest nonstationary mode always belongs to the one-magnon descendants regardless of $J$,
\begin{equation}
\Gamma_{\rm gap}(J,L)
=\Gamma_{S_{\max}-1, \min}(J,L).
\label{eq:descendant-gap-criterion}
\end{equation}
The kink in the one-magnon-descendant curve in Fig.~\ref{fig:Gamma_min} marks the LEP, where the pair with the smallest nonzero wave number $q_1=\pi/L$ becomes complex. Before the LEP, real eigenvalue pairs satisfy $\lambda_{m,+}>|\cos(4J)|>\lambda_{m,-}$, implying $\Gamma_{m,+}<\kappa<\Gamma_{m,-}$, while complex-conjugate pairs have the common decay rate $\kappa$. Since $A(q_m)$ decreases monotonically with $q_m$, the $q_1$ mode has the smallest nonstationary decay rate within the one-magnon descendant subspace. Beyond the LEP, all nonstationary one-magnon eigenvalues have the same modulus $|\cos(4J)|$, yielding $\Gamma_{S_{\max}-1,\min}=\kappa(J)$ and the plateau at unity in Fig.~\ref{fig:Gamma_min}. 
Note that $\kappa(J)$ vanishes at both unitary endpoints, $J=0$ and $J=\pi/4$, where all Floquet eigenvalues have unit modulus. The endpoint values of the normalized decay rates in Fig.~\ref{fig:Gamma_min} should therefore be understood as one-sided limits, rather than as finite decay rates at the unitary points themselves.
Finally, the inset shows that as system size increases, the LEP moves toward $J=\pi/4$, consistent with Eq.~\eqref{eq:one_magnon_LEP}.

\section{Overdamped modes and diffusive dynamics}
\label{sec:diffusion}

In this section, we study the relaxation from the initial N\'eel state towards the long-time Dicke state. By expanding the local gate near the identity point, the effective filtering Hamiltonian is a ferromagnetic Heisenberg model with a spectrum ordered in terms of the total spin $S$. This provides an analytical argument that the slowest decaying mode belongs to the one-magnon-descendant subspace near the identity point. Based on the exact solution, we derive the diffusion coefficient in the long-wavelength limit. Under the diffusive approximation, the Floquet dynamics is characterized by the dynamical exponent $z = 2$, which is verified from the MPS numerical results.

\subsection{Ordering of decay rates near the identity point}
\label{sec:weak-coupling}

We first examine the regimes near the identity point $J\ll1$ at fixed finite $L$. From Eq.~\eqref{eq:projected_gate_regimes}, the projected two-site gate has the expansion
\begin{equation}
 M_{j,j+1}
 = I_{j,j+1}-\kp P^s_{j,j+1}+O(\kp^2),
 \label{eq:small-angle-bond}
\end{equation}
where $\kp = -\ln[\cos(4J)] = 8J^2+O(J^4)$.
Using the exact open-chain product representation gives
\begin{equation}\label{eq:Floquet_identity_point_expansion}
\mathcal M
 = \calI- \kp\sum_{j=1}^{L-1}P^s_{j,j+1}+O(\kp^2).
\end{equation}

With $t$ measured in Floquet periods, the leading unnormalized evolution
is imaginary-time filtering, $\mathcal M^t\simeq
\exp(-t\mathcal H_{\mathrm{filt}})$, where
\begin{equation}
 \begin{aligned}
 \mathcal H_{\mathrm{filt}}
 &=\kp\sum_{j=1}^{L-1}P^s_{j,j+1} = \kp\sum_{j=1}^{L-1}
 \left(\frac14-\mathbf S_j\cdot\mathbf S_{j+1}\right).
 \end{aligned}
 \label{eq:small-angle-heff}
\end{equation}
Here $\mathbf S_j=\boldsymbol\sigma_j/2$, and
$\mathcal H_{\mathrm{filt}}$ is the generator per period. This is a frustration-free ferromagnetic Heisenberg Hamiltonian with
zero ground-state energy. Its role here is not to generate coherent
real-time spin precession, but to suppress nonstationary components
of the postselected state.
The same singlet-projector generator also appears in the
no-jump evolution of dissipative spin chains with engineered
jump operators that convert local singlets into triplets
\cite{Botzung2021}. In contrast, our Gutzwiller circuit
preserves global SU(2) symmetry throughout the conditioned
evolution, selecting the Dicke state through differential
attenuation rather than singlet-to-triplet conversion.

By defining $\calH_{s} \equiv \sum_j P^{s}_{j,j+1}$, the leading conditioned evolution from a normalized initial state can be written as
\begin{equation}
 |\psi_t\rangle\simeq
 \frac{e^{-\kp t\mathcal H_s}|\psi_0\rangle}
 {\big\| e^{-\kp t\mathcal H_s}|\psi_0\rangle \big\|}
 =  \frac{\sum_{\al} c_{\al} e^{-\kp t E_{\al}}|\phi_{\al}\rangle}
 {\big\| \sum_{\al} c_{\al}e^{-\kp t E_{\al}}|\phi_{\al}\rangle \big\|},  
 \label{eq:normalized-effective-state}
\end{equation}
where we decomposed the initial state into the eigenmodes of $\calH_{s}$. Since the $J$-dependence only appears in $\kp$ and not in the eigenvalues of $\calH_{s}$, $\Gamma_{\al} / \kp$ gives a constant $E_{\al}$ in this limit, which is shown numerically in the left part of Fig.~\ref{fig:Gamma_min}. Thus, the whole rescaled relaxation spectrum, rather than any single decay mode, becomes independent of $J$ in this limit.

The effective Hamiltonian also determines which total-spin sector contains the slowest nonstationary mode near $J=0$. Let $E_{S,\min}(L)$ be the lowest eigenvalue of $\mathcal H_s$ restricted to total spin $S$. The ferromagnetic ordering of energy levels (FOEL) for the open nearest-neighbor Heisenberg chain states that these sector minima are strictly decreasing with $S$~\cite{Nachtergaele2004,Nachtergaele2005}. Thus, for every allowed $S<S_{\max}-1$,
\begin{equation}
E_{S, \min}(L)>E_{S_{\max}-1,\min}(L)
>E_{S_{\max},\min}(L)=0.
\label{eq:foel-sector-ordering}
\end{equation}
This is a comparison between the minimal energy of each spin sector and does not imply that every eigenvalue in one sector is below all eigenvalues in another. Note that the Floquet operator is similar to a positive-definite Hermitian matrix for $0<J<\pi/8$, ensuring that its eigenvalues are real and positive. Using the perturbative expansion in Eq.~\eqref{eq:Floquet_identity_point_expansion}, the corresponding decay rates at fixed $L$ satisfy
\begin{equation}\label{eq:Gamma_S_kappa_identity_point}
\Gamma_{S,\min}(J,L)= \kappa E_{S,\min}(L)+O(\kappa^2).
\end{equation}
Because the FOEL inequalities are strict, these higher-order
corrections cannot reverse the ordering for sufficiently small
nonzero $J$ at fixed $L$.  Hence the slowest
nonstationary mode in the zero-magnetization sector belongs to the $S=S_{\max}-1$ multiplet, which is the one-magnon descendant
subspace.

The corresponding long-wavelength scaling is consistent with the
diffusive one-magnon dispersion derived exactly below. The present analytical argument establishes spectral ordering only in a sufficiently small-$J$ neighborhood at fixed $L$, and the validity of this ordering in general values of $J$ requires numerical evidence, as shown in Fig.~\ref{fig:Gamma_min}.

\subsection{One-magnon decay rate near the identity point}
\label{sec:diffusive-rates}

\begin{figure}
 \centering
 \includegraphics[width=1.0\linewidth]{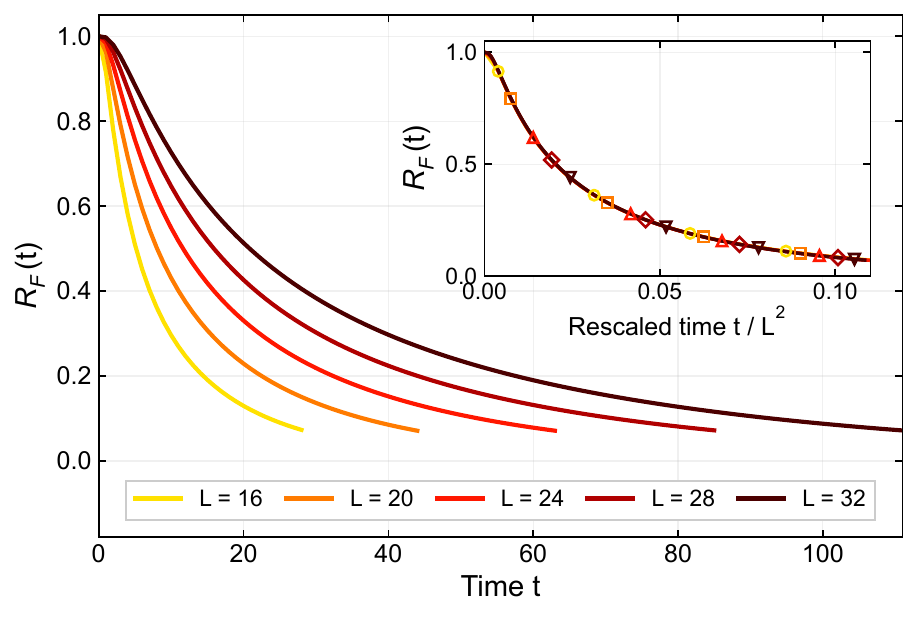}
  \caption{Normalized fidelity residual $R_F(t)$ at fixed $J=0.3$ for different system sizes $L$. The inset shows the data collapse under the rescaled time $t/L^2$. Solid lines connect data sampled at every Floquet period, while four representative points on each curve are marked by open symbols in the inset.}
 \label{fig:decay_FSS}
\end{figure}

\begin{figure*}
 \centering
 \includegraphics[width=1.0\linewidth]{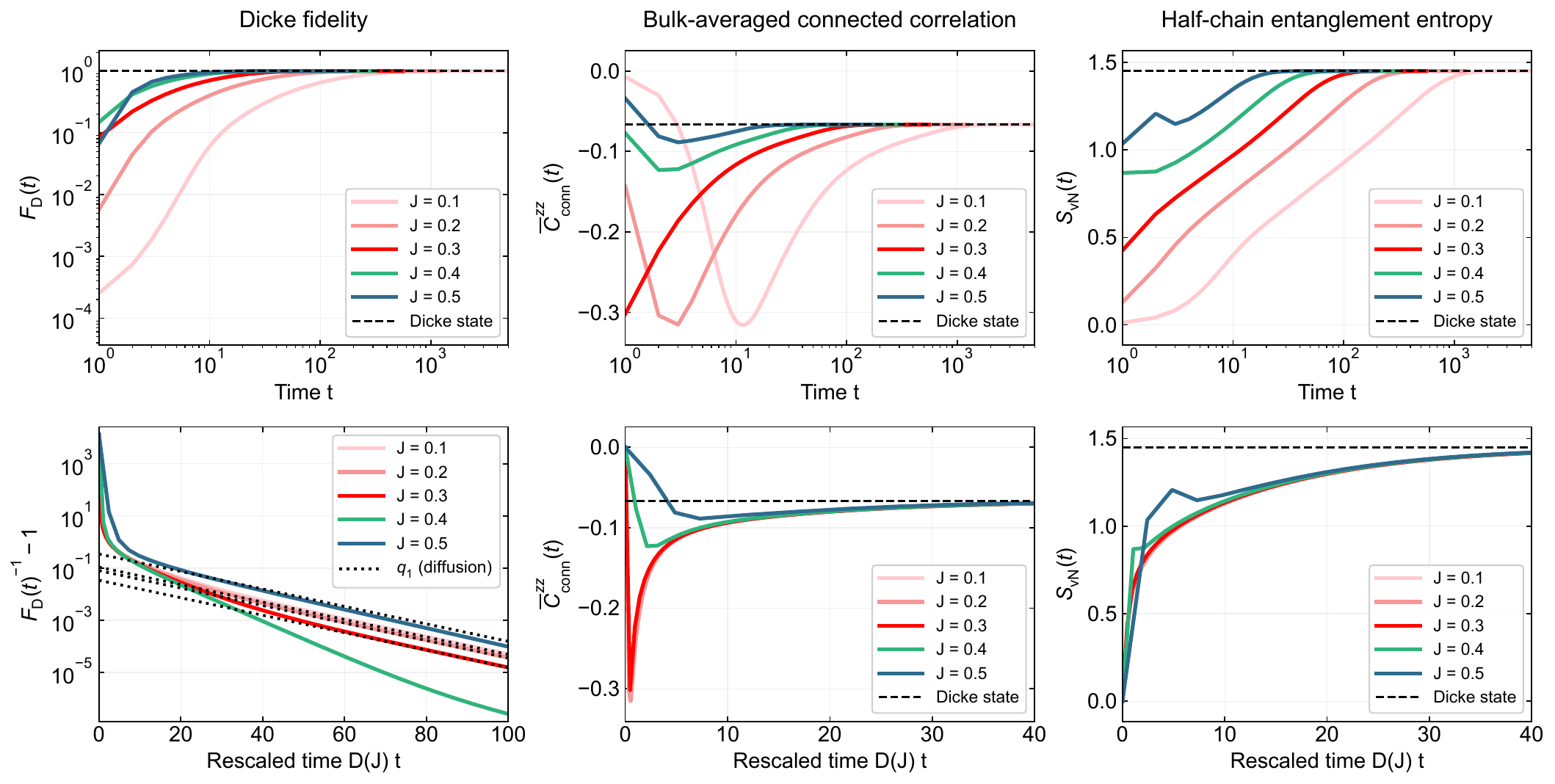}
 \caption{Dynamics in the overdamped regime. The Dicke fidelity, bulk-averaged connected spin correlation, and the half-chain entanglement entropy are calculated from MPS time evolution with a $L = 32$ system. The upper row shows the raw time trace of each quantity, while the lower row shows the rescaled time trace, $D(J) t$. The dotted lines in the lower-left panel indicate the long-time decay slopes predicted by the diffusive approximation, $F_D^{-1}(t)-1\propto \exp\left[{-2D(J)q_1^2t}\right]$, with $q_1=\pi/L$. Note that for $J = 0.4$, the system requires longer Floquet time to reach the diffusive asymptote, as discussed in App.~\ref{app:initial-state}.}
 \label{fig:Dt_collapse}
\end{figure*}

From the previous analysis, the one-magnon descendants have the minimum decay rate and the same spectrum as the one-magnon total-magnetization sector. Therefore, we can utilize the one-magnon exact solution to determine the decay rate in the long-wavelength limit. Starting from the quadratic spectral equation, 
Eq.~\eqref{eq:one_magnon_spectral_equation}, the term $A(q_m)$ can be exactly rewritten as
\begin{align}
A(q_m) = \frac{1+\cos^2(4J)}{2} - \frac{[1-\cos(4J)]^2}{2}\sin^2 (q_m).
\end{align}
For $0<J<\pi/8$ and $0< q_m < \pi/2$, both cosine functions are positive, such that
\begin{align}
A(q_m) - \cos(4J) = \frac{[1-\cos(4J)]^2}{2}\cos^2(q_m) > 0,
\end{align}
and thus the discriminant $A^2(q_m) - \cos^2(4J)$ is also positive.

In the limit of $J\ll1$ ($\kappa\ll1$), the slower mode of each pair has the decay rate
\begin{align}\label{eq:filtering_decay_rate}
\Gamma_{m,+} = -\ln|\ld_{m,+}| \simeq \kp [1-\cos(q_m)],
\end{align}
with $m=1$ corresponding to the slowest nonstationary mode. Expanding this result for $q_m\ll1$ gives $\Gamma_{m,+}\simeq(\kappa/2)q_m^2$, revealing the quadratic dependence on $q_m$, characteristic of diffusive relaxation near the identity point.

To determine the diffusion coefficient beyond the small-$J$ limit, we return to the exact quadratic spectral equation and take the long-wavelength limit $q\to0$ at fixed $J$. At $q=0$, the equation factorizes as
\begin{equation}
 A(0)=\frac{1+\cos^2(4J)}{2},
 \quad (\lambda-1)[\lambda-\cos^2(4J)]=0.
 \label{eq:qzero-branches}
\end{equation}

For any fixed $0<J<\pi/4$, the root $\lambda=1$ is nondegenerate, since $|\cos(4J)|<1$. The eigenvalue branch connected continuously to this root therefore admits the long-wavelength expansion
\begin{equation}
 \begin{aligned}
 &A(q)=A(0)-2s^4q^2+O(q^4),\\
 &\lambda_{\mathrm{slow}}(q)=1-D(J)q^2+O(q^4).
 \end{aligned}
 \label{eq:slow-branch-expansion}
\end{equation}
Substituting these expansions into the quadratic spectral equation and matching terms of order $q^2$ yields the diffusion coefficient
\begin{equation}
D(J)=\frac{4s^4}{1-\cos^2(4J)} =\frac{s^2}{c^2}=\tan^2(2J).
 \label{eq:finite-angle-diffusion}
\end{equation}
Consequently, the decay rate takes the diffusive form
\begin{equation}
\Gamma(q)\equiv-\ln|\lambda_{\mathrm{slow}}(q)|=D(J)q^2+O(q^4) .
\label{eq:diffusive-rate}
\end{equation}
For an open chain of length $L$, the smallest nonzero wave number is $q_1=\pi/L$. Provided this mode lies within the diffusive regime, its characteristic time of amplitude relaxation is estimated as
\begin{align}\label{eq:diffusion_time}
\tau^{(1)}_1(J,L) = \Gamma^{-1}_1(J,L) \simeq \frac{L^2}{\pi^2 D(J)}.
\end{align}
Thus, relaxation governed by the longest-wavelength mode exhibits $\tau\propto L^2$ with the dynamical exponent $z=2$. Diffusive relaxation toward Dicke states has also been observed in adaptive quantum circuits with local SWAP measurements and feedback \cite{Hauser2024}, and subsequently explained through an absorbing random-walk picture \cite{Dorstel2026}. In our circuit, the diffusive time scale instead follows from the exact long-wavelength Floquet dispersion, without feedback-induced mixing of total-spin sectors.

To test the diffusive approximation in the many-body relaxation process, we perform the MPS time evolution for the zero-magnetization sector, starting from the initial N\'eel state. To remove the system-size dependence on the initial value of the Dicke fidelity, we calculate the normalized residual of the Dicke fidelity,
\begin{align}\label{eq:normalized_residual}
R_F(t) = \frac{1-F_D(t)}{1-F_D(0)}, \qquad F_D(0) = \binom{L}{L/2}^{-1},
\end{align}
where $F_D(0)$ is the exact Dicke fidelity of the
N\'eel state. Figure~\ref{fig:decay_FSS} shows that $R_F(t)$ for
different $L$ collapses onto a single curve under
the rescaled time $t/L^2$, consistent with diffusive
relaxation and the dynamical exponent $z=2$.

Finally, note that at the triplet point $J = \pi/8$, the diffusion coefficient remains finite, $D(J) = 1$, in contrast to the divergent $\kp(J)$ as the prefactor of the decay rate derived in Eq.~\eqref{eq:filtering_decay_rate}. In other words, the onset of complex eigenvalues does not by itself remove the asymptotic diffusive branch. However, as we will see in the next section, the triplet point can induce an anomalous initial-state effect that suppresses the dominance of the slowest mode in the long-time dynamics.

\subsection{Long-time diffusive dynamics in MPS calculation}
\label{sec:manybody-relaxation}

To show that the long-time dynamics is indeed captured by the diffusive behavior of the slowest mode, we perform the MPS time evolution from the initial N\'eel state and calculate the time trace of Dicke fidelity, the bulk-averaged connected spin correlation function, and the half-chain entanglement entropy. In Fig.~\ref{fig:Dt_collapse}, the upper panel shows the original time trace of these three quantities under various coupling strengths $J$. At long enough times, all quantities converge to the Dicke state values, shown as dashed lines. In the lower panel, we replot the data in terms of the rescaled time $D(J)\,t$ to show the long-time data collapse under the diffusive approximation. Among the three quantities, the Dicke fidelity is the most straightforward target for testing long-wavelength dominance and provides an analytical reference to compare with.

In Eq.~\eqref{eq:fidelity-general},  we have shown that the Dicke fidelity provides a direct connection to the amplitude decay rates. Suppose that a single mode orthogonal to the Dicke state is the dominant component of the nonstationary part, $|\psi_\perp\rangle=|\phi_\alpha^{(N)}\rangle$,
where $|\phi_\alpha^{(N)}\rangle$ is a normalized 
eigenmode of $\mathcal M$ with real eigenvalue $\lambda_\alpha$
satisfying $0<|\lambda_\alpha|<1$. With $\Gamma_\alpha=-\ln|\lambda_\alpha|$, its coefficient in the
unnormalized state evolves as
\begin{equation}
 {c_\perp(t) \equiv c_\perp\lambda_\alpha^t = c_\perp \left[\sgn\left(\ld_\al\right)\right]^t e^{-\Gamma_\alpha t},}
    \label{eq:fidelity-mode-amplitude}
\end{equation}
and the normalized wavefunction is
\begin{equation}
    |\psi_t\rangle
    =
    \frac{
        c_D|D_L^N\rangle
        +
        c_\perp(t)|\phi_\alpha^{(N)}\rangle
    }{
        \sqrt{|c_D|^2+|c_\perp(t)|^2}
    }.
    \label{eq:fidelity-normalized-state}
\end{equation}
Therefore, the coefficient $c_D$ is a constant throughout the evolution, and the changing weight relative to the Dicke component produces fidelity relaxation. For $c_\perp\neq0$, the fidelity satisfies the exact relation
\begin{equation}
    F_D(t)^{-1}-1
    =
    \left|\frac{c_\perp}{c_D}\right|^2
    e^{-2\Gamma_\alpha t}.
    \label{eq:fidelity-single-mode}
\end{equation}
This is the quantity shown in the lower-left panel of Fig.~\ref{fig:Dt_collapse}. For the black dotted lines, we consider the slowest one-magnon-descendant mode with wavenumber $q_1 = \pi/L$, where its eigenvalue $\ld_{1}$ is the same as the exact solution of the one-magnon sector, and then employ the decay rate with the diffusive approximation, $\Gamma_1 \simeq D(J)q_1^2$. Those lines under the diffusive approximation capture the long-time behavior of $F_D^{-1}(t)-1$ quite well, except for $J = 0.4$. This pronounced deviation is not due to a
breakdown of the diffusive decay rate, but rather to an initial-state projection effect. 
Note that exactly at $J = \pi/8$, the $S=S_{\max}-1$ component of the N\'eel state is annihilated by the first odd-bond layer. In the vicinity of this point, such as $J = 0.4$, this component is strongly attenuated, delaying the emergence of the $q_1$ diffusive tail. In App.~\ref{app:initial-state}, we derive this cancellation and show that the $J=0.4$ N\'eel trajectory eventually approaches the predicted slope in the diffusion limit, while a different initial state, the domain-wall state, reaches this regime at a much earlier time.

\section{Underdamped modes and oscillatory dynamics near the SWAP point}
\label{sec:swap}

In this section, we study the dynamics of the circuit near the SWAP point, $J = \pi/4$, where the recurrence of the state and physical observables is prominent. At the exact SWAP point, the initial state propagates ballistically due to the pure spin SWAP operation and has a recurrence time $t = L$. By expanding the local gate near the SWAP point, we can argue that the slowest decaying modes also belong to the one-magnon-descendant subspace. While the exceptional point of a given eigenmode is determined by $J$, the many-body dynamical regimes are separated into a relaxation-dominated regime and an oscillation-dominated regime by a finite-size control parameter $\kp L$ related to the last exceptional point. From the many-body MPS time evolution, we show the ballistic dynamics and recurrence of observables under various $\kp L$, and extract the long-time oscillatory part from the finite-size data, which is consistent with the analytical result based on the eigenmodes in the one-magnon descendant subspace.

\begin{figure*}
 \centering
 \includegraphics[width=1.0\linewidth]{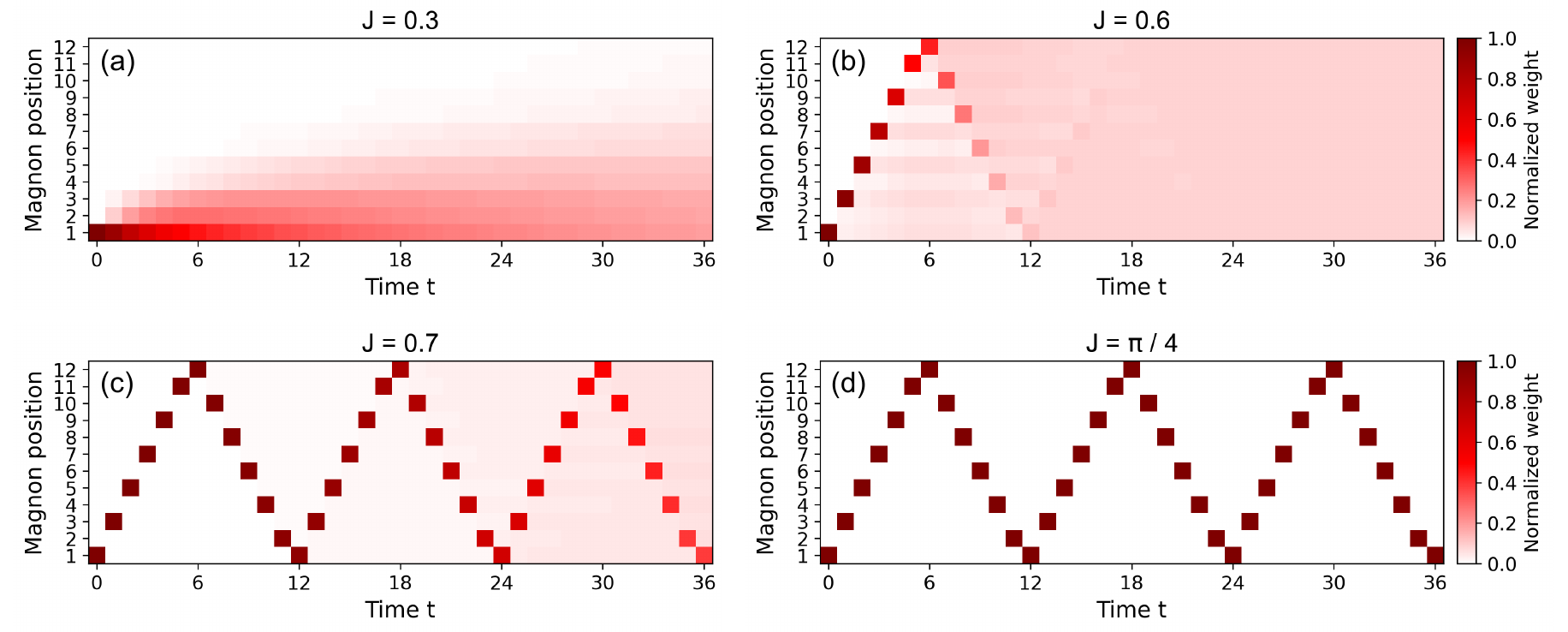}
 \caption{The recurrence of the initial one-magnon state from the pure filtering regime to the exact SWAP point. The normalized weight distribution is shown as a function of time in the one-magnon sector. For $L=12$ system, this sector contains $12$ one-magnon basis states $\ket{j}$, where $j$ indicates the magnon/flipped spin position. The initial product state is chosen as $\ket{1}$. Four different parameters are shown: (a) the pure filtering regime, (b) the filtering-with-SWAP regime with relaxation-dominated dynamics, (c) the filtering-with-SWAP regime with oscillation-dominated dynamics, and (d) the exact SWAP point with purely ballistic propagation.}
 \label{fig:recurrence}
\end{figure*}

\subsection{SWAP trajectories and exact recurrence}
\label{sec:swap-recurrence}

We first consider the unitary SWAP point $J=\pi/4$ in the physical
brickwork geometry. Every projected bond gate then reduces to a
physical spin SWAP operator,
\begin{equation}
\mathcal{M}_{\rm SWAP}
\equiv
\mathcal{M}(\pi/4)
=
\left(
\prod_{\substack{1\leq j<L\\ j\ {\rm even}}}
\Sigma_{j,j+1}
\right)
\left(
\prod_{\substack{1\leq j<L\\ j\ {\rm odd}}}
\Sigma_{j,j+1}
\right),
\label{eq:swap-brickwork}
\end{equation}
where the odd layer acts first. For even $L$, a tagged spin follows
the site cycle
\begin{equation}
1\rightarrow 3\rightarrow\cdots\rightarrow L-1\rightarrow L
\rightarrow L-2\rightarrow\cdots\rightarrow 2\rightarrow 1.
\label{eq:swap-site-cycle}
\end{equation}
Away from the boundaries, spins on the two sublattices therefore
propagate ballistically in opposite directions with a velocity of two sites per Floquet period, while the boundaries reverse their trajectories. The corresponding permutation has order $L$,
\begin{equation}
\mathcal{M}_{\rm SWAP}^{L}=\calI,
\label{eq:swap-full-recurrence}
\end{equation}
so every state recurs after $L$ periods, although a particular state may have a shorter minimal recurrence time. 

In Fig.~\ref{fig:recurrence}, we consider the time evolution for the one-magnon sector starting from a specific one-magnon basis state, and show the dynamical profile of the distribution of weights in this basis. For $J=0.3$, the system is in the pure filtering regime based on the local-gate property, and the initial weight of a single magnon smears into all the basis states. In the long-time limit beyond the time scale of the figure, the wavefunction eventually reaches the Dicke state with a uniform distribution of weights among all basis product states. For $J = 0.6$, it enters the filtering-with-SWAP regime, such that the initial magnon propagates ballistically in early times, but quickly becomes damped and vanishes around $t \sim L$. We consider this as a relaxation-dominated dynamics since the state cannot recur many times before it reaches the Dicke state. For $J = 0.7$, the initial magnon weight can recur several times before fading out, indicating the oscillation-dominated dynamics. Finally, at the exact SWAP point, there is no filtering component in the local gate, leading to purely ballistic SWAP dynamics for the initial magnon, and the Dicke state is no longer reached.

The state-recurrence time $t = L$, however, need not coincide with the period of a particular physical observable. In fact, this recurrence time can be reduced due to symmetries. For even $L$, the Floquet operator with $L/2$ Floquet periods at the SWAP point is equivalent to a spatial reversal operator:
\begin{equation}
\mathcal{M}_{\rm SWAP}^{L/2}=\mathcal{R},
\qquad
\mathcal{R}|n_1,\ldots,n_L\rangle
=
|n_L,\ldots,n_1\rangle.
\label{eq:swap-half-recurrence}
\end{equation}
For a given observable $O$, this leads to 
\begin{equation}
\langle O\rangle_{t+L/2} = \langle\psi_t| \calR^\dagger O \calR
|\psi_t\rangle,
\label{eq:observable-half-recurrence}
\end{equation}
and any $\calR$-invariant observable therefore has a half-recurrence. For example, the half-chain entanglement entropy has the same property because reflection exchanges the two halves, whose entanglement entropies are equal for a pure state. For the even-$L$ N\'eel input, $\mathcal R|\psi_0\rangle=\mathcal X|\psi_0\rangle$, where $\mathcal X=\prod_j\sigma_j^x$ is global spin reversal. Both symmetries commute with the even-$L$ brickwork circuit. Spin-reversal-even observables therefore have the same half-recurrence along the exact SWAP N\'eel trajectory.

\subsection{Ordering  of decay rates near the SWAP point}
\label{sec:swap-filtering}

We next move slightly away from the SWAP point $J=\pi/4$ and define
\begin{equation}
\delta=\frac{\pi}{4}-J,
\qquad
0<\delta\ll 1,
\end{equation}
so that $\kappa(\delta)=-\ln[\cos(4\delta)]=8\delta^2+O(\delta^4)$.
For $\pi/8<J<\pi/4$, expanding the exact factorization of the
projected gate [Eq.~\eqref{eq:projected_gate_regimes}] to first
order in $\kappa$ gives
\begin{equation}
M_{j,j+1}
=
\Sigma_{j,j+1}
\left[
I_{j,j+1}-\kappa P^s_{j,j+1}+O(\kappa^2)
\right],
\label{eq:local-swap-filter-factorization}
\end{equation}
so that the local gate is decomposed into the SWAP permutation and weak singlet filtering.

To determine how this filtering accumulates, we consider $L/2$
Floquet periods, over which the pure SWAP network implements
spatial reversal $\mathcal{R}$. We separate this permutation
from the filtering by moving all SWAP factors to the left in
the operator product. This rearrangement relabels the filtered
pairs, as illustrated by the local identity
\begin{equation}
P^s_{j+1,j+2}\Sigma_{j,j+1}^{\phantom{s}}=\Sigma^{\phantom{s}}_{j,j+1}P^s_{j,j+2},
\label{eq:P_Sigma_swap}
\end{equation}
which follows because conjugation by $\Sigma_{j,j+1}$ exchanges
the site labels $j$ and $j+1$. Repeatedly applying this rule
collects the SWAP factors into $\mathcal{R}$, while each remaining
filter acts on the original spin labels that meet at the
corresponding exchange.

Over this interval, the even open chain undergoes $L(L-1)/2$
adjacent exchanges. A spin label initially to the left of
another lies to its right after spatial reversal, so every
pair of original labels must be exchanged at least once.
Since the total number of exchanges equals the number of
unordered pairs, each pair is exchanged exactly once.
Expanding the product of the relabeled filters to first
order in $\kappa$ therefore gives
\begin{equation}
\mathcal{M}^{L/2}
=
\mathcal{R}
\left[
\calI-\kappa P^s_{\rm all}+O(\kappa^2)
\right],
\quad
P^s_{\rm all}\equiv\sum_{j<k}P^s_{j,k}.
\label{eq:half-orbit-filtering}
\end{equation}
Here $P^s_{j,k}=I_{j,k}/4-\mathbf{S}_j\cdot\mathbf{S}_k$ acts
on the original spin labels, which need not be neighboring.
The all-pair sum thus arises from routing these labels through
nearest-neighbor gates, rather than from microscopic long-range
gates. Further details of the expansion are given in
App.~\ref{app:effective_all_pair_filtering}.

Using
$\mathbf{S}_{\rm tot}^2
=\sum_j\mathbf{S}_j^2
+2\sum_{j<k}\mathbf{S}_j\cdot\mathbf{S}_k$
and $S_{\max}=L/2$, the all-pair sum becomes
\begin{equation}
P^s_{\rm all}
=
\frac{1}{2}
\left[
S_{\max}(S_{\max}+1)\calI
-\mathbf{S}_{\rm tot}^2
\right].
\label{eq:qall-total-spin}
\end{equation}
The weak filtering is therefore diagonal in total spin. Motivated by this result, we can define the averaged filtering generator per Floquet period as
\begin{equation}
\overline{\mathcal{H}}_{\rm filt}
\equiv
\frac{2\kappa}{L}P^s_{\rm all}
=
\frac{\kappa}{L}
\left[
S_{\max}(S_{\max}+1)\calI
-
\mathbf{S}_{\rm tot}^2
\right].
\label{eq:swap-filter-generator}
\end{equation}
For the coarse-grained times $T=nL/2$, the leading contribution in $\kp$ with fixed $\kp T \sim \calO(1)$ therefore gives
\begin{equation}
\mathcal{M}^{T} \simeq
[\mathcal{M}_{\rm SWAP}]^{T}\,
e^{-T\overline{\calH}_{\rm filt}},
\label{eq:swap-envelope}
\end{equation}
where we use the property that $P^s_{\rm all}$ is permutation invariant and thus commutes with the SWAP operator. For the damping term, a state in total-spin sector $S$ consequently has the leading
amplitude decay rate
\begin{equation}\label{eq:Gamma_S_kappa_SWAP_point}
\Gamma_S=\frac{\kappa}{L}
\left[
S_{\max}(S_{\max}+1)-S(S+1)
\right]
+O(\kappa^2).
\end{equation}
The maximal-spin Dicke multiplet, $S=S_{\max}$, has zero
decay rate, $\Gamma_{S_{\max}}=0$, while the smallest
nonzero leading-order coefficient occurs for
$S=S_{\max}-1$, corresponding to the one-magnon
descendants. The exact one-magnon solution provides a
stronger result: for fixed finite even $L$ and beyond
the one-magnon LEP, all modes in this subspace have
the exact decay rate
\begin{equation}
\Gamma_{S_{\max}-1}
=\kappa=8\delta^2+O(\delta^4).
\label{eq:swap-descendant-rate}
\end{equation}
Since all lower-$S$ sectors have strictly larger
leading-order decay rates, the one-magnon descendants
are the slowest nonstationary modes in every
magnetization sector containing them, sufficiently
close to the SWAP point. As in the small-$J$ FOEL
argument of Sec.~\ref{sec:weak-coupling}, this ordering
is established locally in parameter space at fixed
system size. Its validity at intermediate $J$ is
assessed by the ED criterion in
Eq.~\eqref{eq:descendant-gap-criterion}. At the exact SWAP point, however, all Floquet eigenvalues have unit modulus, and the decay-rate hierarchy disappears.

\begin{figure*}
 \centering
 \includegraphics[width=1.0\linewidth]{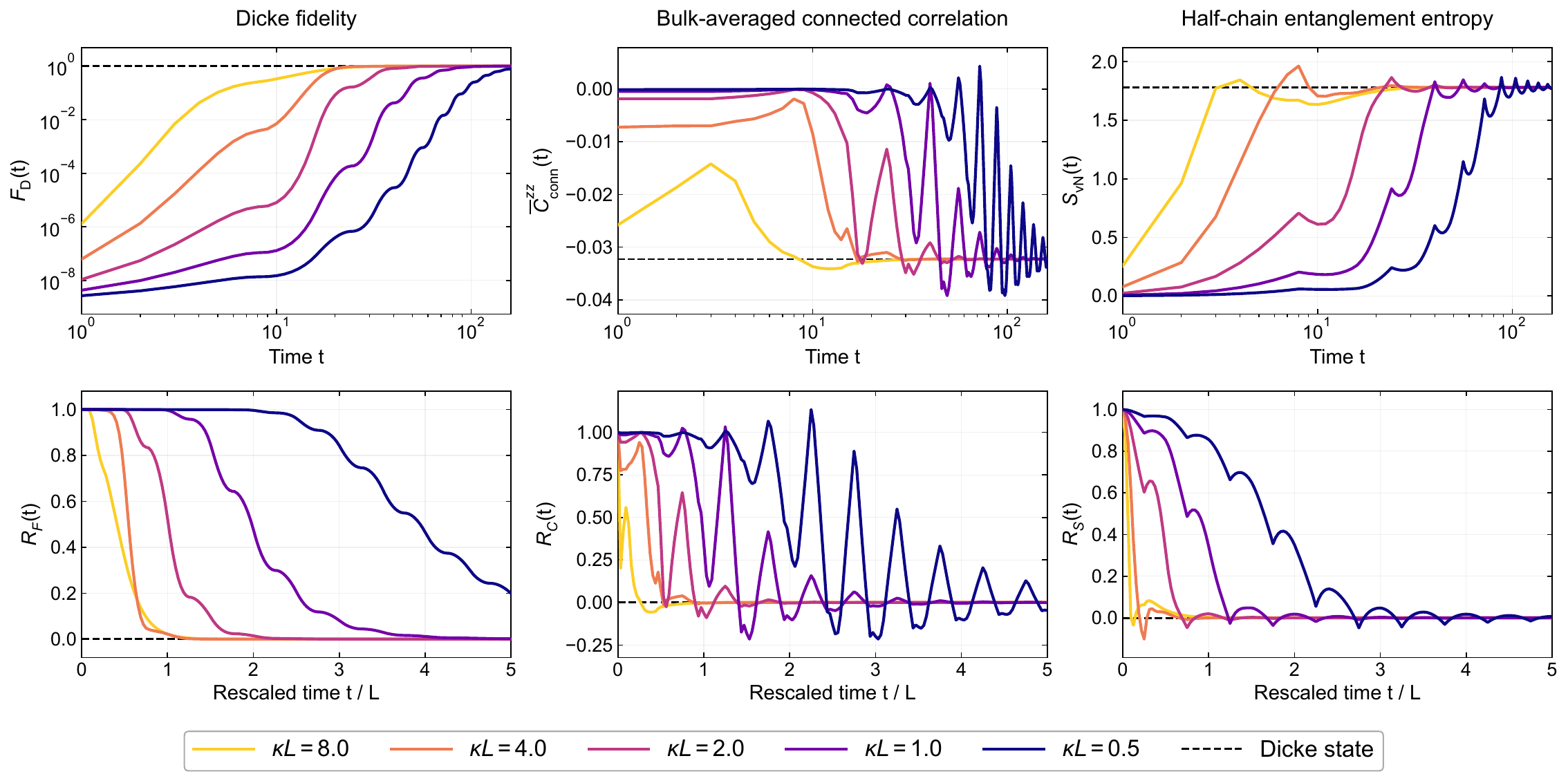}
 \caption{MPS Dynamics with fixed system size, $L = 32$. The Dicke fidelity, bulk-averaged connected spin correlation, and the half-chain entanglement entropy are calculated under different $J$. The upper row shows the raw time trace of each quantity, while the lower row shows the normalized residual of the Dicke fidelity, the normalized residual of the bulk-averaged connected correlation, and the normalized residual of the half-chain entanglement entropy, as a function of the rescaled time, $t / L$. Decreasing $\kp L$ reveals recurrence during relaxation. The fidelity remains monotonic while its growth rate is modulated, whereas the connected correlation exhibits damped oscillations about its Dicke value. For smaller $\kp L$, the spacing of the peaks approaches the half-recurrence scale $L/2$, most clearly in $R_C(t)$.}
 \label{fig:tL_collapse}
\end{figure*}


\subsection{One-magnon decay rate near the SWAP point}

Here we derive the decay rate and oscillation frequency near the SWAP point, based on the one-magnon quadratic equation, Eq.~\eqref{eq:one_magnon_spectral_equation}. For $\pi/8 < J < \pi/4$, we define $e^{-\kp} = -\cos(4J)$ since $\cos(4J) < 0$. In this regime, the discriminant, $A^2(q)-\cos^2(4J)$, is not necessarily positive, and we can use it to solve for the exceptional point in the wavenumber:
\begin{align}
\sin [q_{\rm EP}(J)] = \frac{1-e^{-\kp}}{1+e^{-\kp}} = \tanh\frac{\kp}{2} = \frac{1}{D(J)} .
\end{align}
The wavenumber $q_{\rm EP}(J)$ determines the threshold for eigenmodes to become complex: the paired one-magnon eigenvalues are real if $q<q_{\rm EP}(J)$, while they form a complex-conjugate pair if $q>q_{\rm EP}(J)$. Note that $q_{\rm EP}(J)$ is a monotonically decreasing function in $\pi/8<J<\pi/4$, such that more and more eigenmodes become complex as $J$ increases, and eventually all modes are complex (except for $\ld_{L/2} = \cos(4J)$ and $\ld_0 = 1$) as $q_{\rm EP}(J) \to 0$ at the SWAP point.

Near the SWAP point and taking the long-wavelength limit, the discriminant and slower decay rate are approximately 
\begin{align}
A^2(q)-\cos^2(4J) \simeq \kp^2 - 4q^2, \quad \Gamma_{+} \simeq \kp - \sqrt{\kp^2-4q^2}.
\end{align}
For $4q^2 < \kp^2$, the eigenmodes remain real and the slowest decay rate is $\Gamma_{\rm slow} \simeq 2q^2/\kp \sim q^2/4\dt^2$. However, when $4q^2 > \kp^2$, the eigenmodes become complex, and the eigenvalue contains the oscillatory part
\begin{align}
\lambda_{\pm}(q) = e^{-\kp}e^{\pm i\om_q(\kp)}, \qquad \om_q(\kp) \equiv \sqrt{4q^2-\kp^2} .
\end{align}

In this complex regime, $\kappa$ controls the amplitude damping, while $\omega_q$ controls the oscillatory phase. At fixed $0<q<\pi/2$ and $\delta\to 0$, we get $\kp \to 8\dt^2$ and $\om_q \to 2q$, such that the damping rate vanishes while the oscillation frequency reaches its maximum.

The long-wavelength limit, $q \to 0$, however, needs to be considered with caution. With fixed $\dt \ll 1$, the diffusion
coefficient becomes
\begin{align}
D(J) =\cot^2(2\delta)= \coth\left(\frac{\kappa}{2}\right)=
\frac{1}{4\delta^2} -\frac{2}{3} +O(\delta^2),
\label{eq:swap-diffusion-divergence}
\end{align}
such that $q_{\rm EP}(\dt) = 4\dt^2 + O(\dt^4)$. Hence, the divergence of $D(J)$ is accompanied by a collapse of the
wavenumber interval in which the diffusive expansion applies. More precisely, the diffusive decay rate $\Gamma(q) = D(J)q^2$ in the near-SWAP regime describes $q\ll q_{\rm EP}(J)$, not merely $q\ll1$. Approaching the SWAP point therefore
does not imply arbitrarily rapid relaxation at a fixed nonzero
$q$. For any fixed $q>0$, sufficiently small $\delta$ instead places the mode in the complex regime $q>q_{\rm EP}(J)$, where $\Gamma(q)=\kappa\simeq 8\delta^2$ and the damping vanishes as the SWAP point is approached, as discussed above. The divergence of $D$ as $\dt \to 0$ thus reflects a noncommuting order of limits between $q\rightarrow0$ and $\delta\rightarrow0$.

Near the SWAP point, we can define a dimensionless control parameter to describe the crossover from the relaxation-dominated regime to the oscillation-dominated regime. In a finite-size system, considering $q_1 = \pi/L$, $q_{\rm EP} \simeq \kp/2$, and $\om_q \simeq 2q_1$, the threshold for the slowest mode becoming complex is also the ratio between the relaxation and oscillation time scales
\begin{align}
\frac{q_{\rm EP}}{q_1} = \frac{1/\om_q}{1/\Gamma} = \frac{\kp L}{2\pi}.
\end{align}
When $\kp L > 2\pi$, the slowest mode remains real and the relaxational dynamics dominates, while in $\kp L < 2\pi$, the oscillatory dynamics becomes prominent. Therefore, for $\pi/8 < J < \pi/4$ where both local filtering and SWAP permutation are present, the control parameter $\kp L$ can further indicate different dynamical regimes for a finite-size system.


\subsection{Long-time oscillatory dynamics in MPS calculation}
\label{sec:swap-observables}

In Fig.~\ref{fig:tL_collapse}, we show how damped recurrences emerge during convergence to the Dicke state. We fix the system size and increase $J$ toward the SWAP point with different control parameter $\kp L$. The Dicke state remains the long-time attractor throughout this sweep, while the trajectory towards it changes substantially. At larger $\kp L$, repeated oscillatory structures are strongly attenuated. Reducing $\kp L$ to the order of unity reveals oscillatory features in the relaxation, most clearly in the connected spin correlation.

The three observables in the upper row display distinct signatures of oscillatory dynamics. The Dicke fidelity increases monotonically, as discussed in Sec.~\ref{sec:dicke-convergence}, but exhibits alternating intervals of slow and fast growth, resulting in a staircase-like structure. The connected spin correlation exhibits damped oscillations about its Dicke-state value, while the half-chain entropy develops steps and transient overshoots. Physically, singlet filtering generates quantum correlations from the initial product state, while SWAP permutations redistribute these correlations and the associated entanglement. Neither observable is constrained to approach its Dicke-state value monotonically. In particular, the entropy overshoots are consistent with the fact that the Dicke state does not maximize the half-chain entropy. The recurrence scale also has a direct geometric interpretation. At the SWAP point, evolution over $L/2$ periods implements spatial reflection, which preserves both the reflection-symmetric bulk average of the nearest-neighbor correlation and the half-chain entropy of a pure state. This provides a natural recurrence scale of $L/2$ near the SWAP limit, while filtering damps the oscillatory structure and drives convergence to the Dicke state at the same time.

In the lower row of Fig.~\ref{fig:tL_collapse}, we present the normalized residuals of these observables, defined in Eq.~\eqref{eq:normalized_residual} and Eq.~\eqref{eq:residual_observables}, while rescaling the time into $t/L$. The alignment of the peak positions in $R_C(t)$ and their spacing of $1/2$ near the SWAP point is a direct signature of the $L/2$-period oscillatory dynamics.

For $L = 32$, first and last exceptional points happen at $J_{\rm FEP} \approx 0.393$ ($\kp_{\rm FEP}L \approx 192.85$) and $J_{\rm LEP} \approx 0.634$ ($\kp_{\rm LEP}L \approx 6.29$), respectively. The LEP marks the complexification of the slowest one-magnon descendant and hence the spectral onset of oscillatory long-time dynamics. Accordingly, the $\kappa L=8$ trace remains on the pre-LEP side, whereas the traces with $\kappa L\le4$ lie beyond the LEP. Nevertheless, crossing the LEP alone does not guarantee a pronounced oscillation, since damping remains substantial when $\kappa L$ is of order $2\pi$. Visible oscillation becomes progressively more prominent as $\kappa L$ is reduced toward unity, where the oscillation is clearly resolved across multiple observables. The detailed manifestation remains observable-dependent: the connected correlation displays phase-resolved oscillations, whereas the fidelity and entanglement entropy encode the same oscillation scale primarily through shoulders and step-like structures.

\begin{figure}
 \centering
 \includegraphics[width=1.0\linewidth]{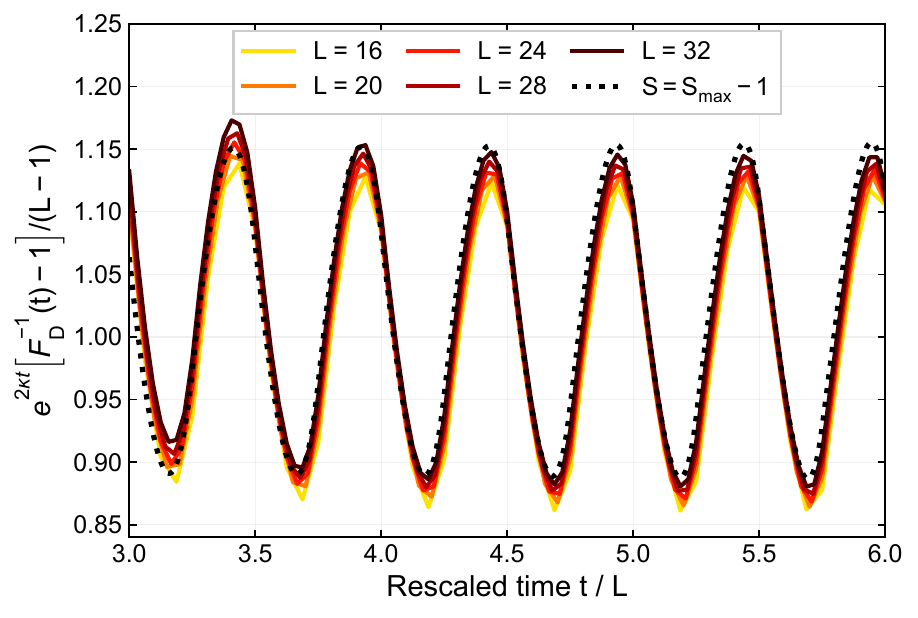}
 \caption{Long-time scaling of the Dicke-fidelity residual for a N\'eel initial state at fixed $\kappa(J) L=1$, where $L = 16, 20, 24, 28, 32$ and $J$ is changed accordingly. The exponential factor compensates the descendant-sector damping envelope, while $L-1$ in the denominator removes its initial weight relative to the Dicke component. The curves exhibit an approximate collapse onto a common oscillatory waveform at late times. {The black dotted curve shows the exact $S=S_{\max}-1$ descendant-sector result calculated at $L =1024$ with $\kappa L=1$, serving as a large-size reference without fitting parameters.} }
 \label{fig:oscillation_FSS}
\end{figure}

In Fig.~\ref{fig:oscillation_FSS}, we compare the long-time fidelity dynamics for different system sizes at fixed $\kappa L=1$. The oscillation becomes particularly clear in the compensated inverse-fidelity residual, $e^{2\kp t}(L-1)^{-1}\left[F_D^{-1}(t)-1\right]$, plotted against $t/L$, where $t$ counts integer Floquet periods.
The exponential factor is applied to compensate for the decaying envelope shared by different curves with the same $\kp L$ because it can be written as $\exp\left[2 (\kp L)\frac{t}{L}\right]$. The $L-1$ factor helps to remove the remaining size dependence in the amplitudes, which comes from the initial weights of the Dicke component and the one-magnon descendant component. 
After the initial transient, the MPS trajectories exhibit an approximate data collapse onto a common oscillatory waveform for this quantity, which is the isolated oscillation profile and can be explained analytically. 

To understand the origin of this oscillatory behavior, we consider a minimal model that consists of the Dicke state and one complex-conjugate pair, where $\calM\ket{\phi_{\pm}} = \ld_{\pm}\ket{\phi_\pm}$. It is important to include a pair of non-Dicke eigenmodes to see the interference effect in the underdamped regime. In this three-mode model, the unnormalized state at time $t$ is
\begin{align}
\ket{\widetilde \psi_t} = c_{D}\ket{D}+c_{+}\ld_{+}^t\ket{\phi_+}+c_{-}\ld_{-}^{t}\ket{\phi_-},
\end{align}
where $c_{\pm}$ is the initial amplitudes of the non-stationary mode $\ket{\phi_{\pm}}$. To calculate its norm, we first note that the Dicke orthogonality with other eigenstates eliminates cross terms between the Dicke component and the complex pair. However, due to the non-normality of $\calM$, the cross terms between $\ket{\phi_+}$ and $\ket{\phi_{-}}$ need not vanish. As a result, the oscillation arises from interference within the non-Dicke components. The eigenvalues of $\calM$ contain both the damping part and the oscillatory part, $\ld_{\pm} = e^{-\kp}e^{\pm i\om}$, such that the norm can be written as 
\begin{align}
\braket{\widetilde\psi_t}{\widetilde \psi_t} = |c_D|^2 + e^{-2\kp t}\left[A+2\operatorname{Re}\left(Be^{-2i\om t}\right)\right],
\end{align}
and the inverse-fidelity deviation is 
\begin{align}
F_D^{-1}(t)-1=\frac{e^{-2\kappa t}}{|c_D|^2}
\left[
A+2\operatorname{Re}\!\left(Be^{-2i\omega t}\right)
\right],
\label{eq:vid_pair_interference}
\end{align}
where $A=|c_+|^2+|c_-|^2$ and
$B=c_+^*c_-\langle \phi_+|\phi_-\rangle$. Assuming that the dominant contribution at long times is from the $q_1 = \pi/L$ mode, the oscillatory phase factor can be rewritten as
\begin{align}\label{eq:oscillatory-phase}
\cos\left[2(L\om)\frac{t}{L}+\varphi\right] \simeq \cos\left[2\sqrt{(2\pi)^2-(\kp L)^2}\,\frac{t}{L}+\varphi\right],
\end{align}
indicating that under fixed $\kp L < 2\pi$, different curves collapse into a common curve. 
This three-mode construction explains how oscillations can appear
in the compensated residual even though the fidelity itself remains monotonic. 
It is an illustrative model: the shared decay rate of the descendant modes does not generally select a single conjugate
pair at long times, since different complex modes $q_m$ in the one-magnon descendant subspace have the same decay rate.
The full waveform additionally depends on initial-state weights and eigenvector overlaps, and a quantitative comparison requires retaining the complete $S=S_{\max}-1$ sector, as the dotted line in Fig.~\ref{fig:oscillation_FSS}. Using SU(2) symmetry, its contribution is obtained by directly propagating the initial-state projection in the exact one-magnon representation, without fitting the frequency, phase, or amplitude. 
Its close agreement with the long-time MPS results supports the interpretation that the compensated fidelity residual is predominantly governed by coherent interference within this descendant manifold, with lower-spin sectors becoming subleading. The agreement across different system sizes is also consistent with a common fixed-$\kp L$ scaling form for these oscillations, as in Eq.~\eqref{eq:oscillatory-phase}.

\section{Conclusion}
\label{sec:conclusion}

In this work, we investigated a Gutzwiller circuit in which 
single occupancy is repeatedly enforced during coherent spin-resolved fermion hopping. The comparison with the static Hubbard model reveals both a shared microscopic ingredient and a fundamental distinction. In both settings, doublon--holon excitations mediate spin processes within the singly occupied subspace. In the Hubbard chain at strong repulsion, virtual charge fluctuations generate antiferromagnetic superexchange. 
In the circuit, hopping generates transient doublon–holon configurations without an onsite Hubbard interaction, and subsequent Gutzwiller projection converts their return amplitudes into effective filtering of local singlets.
In the small-$J$ limit, the resulting Floquet dynamics is governed by a sum of singlet projectors, {equivalent to a filtering Hamiltonian with ferromagnetic Heisenberg interactions.}

This distinction changes the spin sector favored by the nonunitary time evolution. In the zero-magnetization sector, the time-evolved state in the Gutzwiller circuit generally converges to the maximal-spin Dicke state, in contrast to the many-body singlet ground state of the static Hubbard chain. Using the exact factorization of the Floquet operator to projected two-site gates, we showed that the Dicke state is the unique nondecaying state within each fixed-magnetization sector for $0<J<\pi/4$. Any initial state with nonzero Dicke overlap converges to this state under nonunitary evolution, with monotonically increasing fidelity. This selection occurs through differential attenuation of the total-spin components already present in the initial state, rather than through equilibration toward a ground state. It persists beyond weak hopping, including the regime where the singlet filtering is accompanied by spin SWAP operations.

Global SU(2) symmetry provides an exact connection between the one-magnon problem and relaxation in many-body magnetization sectors~\cite{SchutzSandow1994}. The nonuniform one-magnon modes generate descendants with total spin $S=S_{\max}-1$, describing the smallest total-spin deviation from the Dicke manifold. Analytical arguments establish these descendants as the slowest nonstationary modes near both unitary endpoints at fixed finite size, while numerical spectra support this ordering throughout the intervening parameter range. Their exact spectrum reveals a long-wavelength diffusive branch, $\Gamma(q)\simeq D(J)q^2$, together with mode-dependent exceptional points at which pairs of real eigenvalues become complex conjugates. The circuit therefore retains asymptotically diffusive relaxation at sufficiently long wavelengths even when shorter-wavelength modes exhibit damped oscillations.

Near the SWAP point, weak filtering coexists with ballistic spin permutations. At fixed finite size, a leading-order expansion over a half-recurrence shows that the SWAP network distributes local filtering over all pairs of spin labels, producing a coarse-grained generator determined by total spin. At the exact SWAP point, the evolution recurs after $L$ periods and leads to spatial reflection after $L/2$ periods. Away from this point, the filtering scale $\kappa=-\ln|\cos(4J)|$ introduces damping, and the combination $\kappa L$ compares this damping with the ballistic recurrence time. The resulting crossover from relaxation-dominated to oscillation-dominated dynamics concerns how the same Dicke state is approached, rather than a change in the selected state. Importantly, the oscillatory modes need not produce pronounced recurrences before their amplitudes are attenuated, and we define the practical scale $\kp L \sim 1$ to indicate this crossover.

Exact diagonalization and matrix-product-state simulations connect this spectral and real-space picture to many-body observables. Singlet filtering generates correlations from product inputs, while spin permutations redistribute these correlations and their associated entanglement. 
For the N\'eel trajectories studied here, the long-time inverse-fidelity deviation profiles agree with propagation within the full one-magnon-descendant manifold, without fitting their frequency, phase, or amplitude. Initial-state overlaps and observable selection rules remain essential, however, because the slowest spectral mode need not provide the leading visible contribution to a particular relaxation trace.

Taken together, these results connect a Hubbard-inspired occupancy constraint to conditional entangled-state selection, non-Hermitian spectral structure, and many-body relaxation within a single microscopic circuit. The exact descendant spectrum and the controlled limits near the identity and SWAP points provide complementary benchmarks for understanding dynamics beyond equilibrium spin Hamiltonians. Natural extensions include finite Hubbard interactions and partial Gutzwiller projection, which would provide a setting for exploring the interplay of coherent superexchange, charge fluctuations, and measurement-induced spin filtering. More broadly, our results show that the many-body consequences of an occupancy constraint depend not only on which configurations are excluded, but also on the dynamical mechanism by which that constraint is enforced.

\begin{acknowledgements}
It is our pleasure to thank UW-Madison colleagues I. Esterlis, R. Joynt, M. Vavilov, and B. Woods for valuable input. 
Support for this research was provided by the Office of the Vice Chancellor for Research and Graduate Education at the University of Wisconsin–Madison with funding from the Wisconsin Alumni Research Foundation (W.-H.K. and E.J.K.). The authors acknowledge the use of OpenAI's ChatGPT (GPT-5.6 Sol and GPT-6 Astra) as auxiliary tools for scientific discussions, checking analytical derivations, code development, and manuscript editing. For editing and reviewing, the authors further acknowledge feedback from Anthropic's Claude (Opus 5.5). All AI-assisted outputs were critically reviewed and independently verified by the authors, who take full responsibility for the scientific content and conclusions of this work.
\end{acknowledgements}

\appendix


\section{Fermionic circuit and ordering conventions}
\label{App:fermion_ordering}

We first obtain a local two-row qubit representation of the
fermionic hopping layers in Sec.~\ref{sec:model} using the
spin-major Jordan--Wigner transformation. We then convert this
representation to the site-major coordinates underlying the physical
spin basis used throughout the main text. Within the singly occupied
subspace, the required fermionic reordering phases reduce, up to a
sector-dependent sign, to staggered on-site phases. This allows the
projected spin dynamics to be implemented by two XY chains with
opposite hopping parameters.

\subsection{Spin-major Jordan--Wigner representation}

We order the fermionic modes in the spin-major ordering convention as
$(1\up,\ldots,L\up;1\dw,\ldots,L\dw)$, with all spin-up modes preceding
all spin-down modes. The corresponding Fock basis is
\begin{equation}
\ket{\mathbf x;\mathbf y}_{\mathrm{spin}}
=\left[\prod_{j=1}^L(c_{j\up}^{\dagger})^{x_j}\right]
 \left[\prod_{j=1}^L(c_{j\dw}^{\dagger})^{y_j}\right]
 \ket{\mathrm{vac}},
\label{eq:app-sm-basis}
\end{equation}
where $\mathbf x$ and $\mathbf y$ are binary occupation strings,
with $x_j=n_j^{(\up)}$ and $y_j=n_j^{(\dw)}$. All products of creation
operators are ordered by increasing site index. With spin-major encoding, these states correspond to the qubit-basis states $\ket{\mathbf x;\mathbf y}_q$.

For an occupation qubit, we define
\begin{equation}
a=\ket{0}\bra{1}=\frac{X+iY}{2},\qquad
\hat n=a^\dagger a=\frac{1-Z}{2}.
\end{equation}
Operators on different qubits commute, and the fermionic
anticommutation relations are implemented by the Jordan--Wigner map
\begin{equation}
\begin{aligned}
c_{j\up}=\left(\prod_{k<j}Z_{k\up}\right)a_{j\up}, \quad c_{j\dw}=\mathcal K_{\up}
\left(\prod_{k<j}Z_{k\dw}\right)a_{j\dw},
\end{aligned}
\label{eq:app-jw}
\end{equation}
where $\mathcal K_{\up} = \prod_{k=1}^L Z_{k\up}$ ensures anticommutation between the two
fermionic species. For nearest-neighbor hopping on either row, the
common Jordan--Wigner strings cancel, including
$\mathcal K_{\up}^2=I$ for the down row. Using $a^\dagger Z=a^\dagger$,
we obtain
\begin{equation}
\begin{aligned}
c_{j\sigma}^{\dagger}c^{\phantom{\dg}}_{j+1,\sigma}+\mathrm{H.c.}
&=\frac12\left(X_{j\sigma}X_{j+1,\sigma}
+Y_{j\sigma}Y_{j+1,\sigma}\right).
\end{aligned}
\end{equation}
Consequently, the row gate defined in Eq.~\eqref{eq:row-unitary} has
the matrix representation
\begin{equation}
U^{(\sigma)}_{j,j+1}(J)=
\begin{pmatrix}
1&0&0&0\\
0&c&-is&0\\
0&-is&c&0\\
0&0&0&1
\end{pmatrix},
\label{eq:app-row-gate}
\end{equation}
where $c=\cos(2J)$ and $s=\sin(2J)$, in the ordered basis
$(\ket{00},\ket{01},\ket{10},\ket{11})$.

For later use, define the two-row hopping layer and the corresponding
unitary over one period by
\begin{equation}
\begin{aligned}
\calV_p(J_\up,J_\dw)
&=\calU_p^{(\up)}(J_\up)\,\calU_p^{(\dw)}(J_\dw),\\
\calV_F(J_\up,J_\dw)
&=\calV_e(J_\up,J_\dw)\,\calV_o(J_\up,J_\dw).
\end{aligned}
\end{equation}
The spin-independent fermionic unitary $\calU_F$ of
Sec.~\ref{sec:model} is represented exactly by $\calV_F(J,J)$
in spin-major coordinates, before any Gutzwiller projection.
The local single-occupancy projector is diagonal in the occupation basis,
\begin{equation}
p_j=\hat n_{j\up}(1-\hat n_{j\dw})
+(1-\hat n_{j\up})\hat n_{j\dw}
=\frac{1-Z_{j\up}Z_{j\dw}}{2}.
\label{eq:app-onsite-projection}
\end{equation}

\subsection{Conversion to physical site-spin coordinates}

Although spin-major ordering makes the hopping gates local on each
row, the physical spin-product states introduced in Sec.~\ref{sec:model}
are defined with creation operators ordered by physical site. In
particular, the physical spin-raising operator
$S_j^+=c_{j\up}^{\dagger}c^{\phantom{\dg}}_{j\dw}$ in spin-major coordinates contains
an inter-row Jordan--Wigner string,
\begin{equation}
S_j^+=a_{j\up}^{\dagger}
\left(\prod_{k>j}Z_{k\up}\right)
\left(\prod_{k<j}Z_{k\dw}\right)a^{\phantom{\dg}}_{j\dw}.
\label{eq:app-transverse-string}
\end{equation}
To express the dynamics in the usual site-spin basis, in which
physical spin operators act as local spin-$1/2$ matrices, we therefore
convert the spin-major representation to the site-major ordering
$(1\up,1\dw,2\up,2\dw,\ldots,L\up,L\dw)$.
The corresponding Fock basis is
\begin{equation}
\ket{\mathbf x;\mathbf y}_{\mathrm{site}}
=\prod_{j=1}^L(c_{j\up}^{\dagger})^{x_j}
(c_{j\dw}^{\dagger})^{y_j}\ket{\mathrm{vac}}.
\end{equation}
Its restriction to single occupancy gives precisely the spin-product
basis defined in Sec.~\ref{sec:model}. Reordering the creation operators
gives
\begin{equation}
\begin{aligned}
\ket{\mathbf x;\mathbf y}_{\mathrm{site}}
&=(-1)^{\eta(\mathbf x,\mathbf y)}
\ket{\mathbf x;\mathbf y}_{\mathrm{spin}},
\end{aligned}
\label{eq:app-fock-sign}
\end{equation}
where $\eta(\mathbf x,\mathbf y)=\sum_{k<j}y_kx_j$.
Each occupied down-spin mode at site $k$ crosses every occupied
up-spin mode at $j>k$, giving one minus sign per exchange.
Keeping the orbital labels fixed, the diagonal change of coordinates
on the occupation-qubit space is therefore
\begin{equation}
W=\exp\left(i\pi\sum_{k<j}\hat n_{k\dw}\hat n_{j\up}\right),
\qquad W^\dagger=W^{-1}=W.
\label{eq:app-ordering-operator}
\end{equation}
The site-major matrix of the full hopping unitary is
\begin{equation}
\calU_{F,\mathrm{site}}=W\calV_F(J,J)W,
\label{eq:app-unitary-conversion}
\end{equation}
which holds on the full Fock space. Since $W$ is diagonal
in the occupation basis, it commutes with $\calP_G$.

\subsection{Opposite hopping parameters in the projected circuit}

We now restrict the input and output to the singly occupied subspace
with $N$ up spins, denoted by $\mathcal H_{G,N}$, and let
$\calP_{G,N}$ be its projector. Writing $x_j=n_j$ and $y_j=1-n_j$,
with $N=\sum_j n_j$, the reordering exponent becomes
\begin{equation}
\begin{aligned}
\eta_G(\mathbf n)&=\sum_{k<j}(1-n_k)n_j=\sum_j(j-1)n_j-\binom N2.
\end{aligned}
\label{eq:app-projected-sign}
\end{equation}
Introduce the staggered phase operator on the down row,
\begin{equation}
R_\dw=\prod_{j\,\mathrm{even}}Z_{j\dw}.
\end{equation}
On a singly occupied configuration, its eigenvalue is
$(-1)^{\sum_j(j-1)(1-n_j)}$. Combining this exponent with
Eq.~\eqref{eq:app-projected-sign} gives the configuration-independent
integer $\binom L2-\binom N2$. Hence
\begin{equation}
W\calP_{G,N}=\gamma_N R_\dw\calP_{G,N},
\qquad \gamma_N=(-1)^{\binom L2-\binom N2}.
\label{eq:app-staggered-phase}
\end{equation}
Thus, within a fixed-$N$ singly occupied sector, the reordering
transformation reduces to staggered on-site $Z$ operations up to
an overall sign.

Every nearest-neighbor bond joins opposite sublattices. Since
$R_\dw a_{j\dw}R_\dw=(-1)^{j-1}a_{j\dw}$, conjugation by $R_\dw$
reverses the sign of the XY generator on each down-row bond, while
leaving the up row unchanged. In particular,
\begin{equation}
R_\dw U^{(\dw)}_{j,j+1}(J)R_\dw
=U^{(\dw)}_{j,j+1}(-J)
=\left[U^{(\dw)}_{j,j+1}(J)\right]^*.
\end{equation}
Using $R_\dw^2=I$ throughout the gate sequence gives
\begin{equation}
R_\dw\calV_F(J,J)R_\dw=\calV_F(J,-J).
\end{equation}
Combining this identity with Eqs.~\eqref{eq:app-unitary-conversion}
and \eqref{eq:app-staggered-phase}, and using $\gamma_N^2=1$, we obtain
\begin{equation}
\begin{aligned}
\mathcal M_{\mathrm{site},N}
&=\calP_{G,N}\calU_{F,\mathrm{site}}\calP_{G,N}\\
&=\calP_{G,N}\calV_F(J,-J)\calP_{G,N},
\end{aligned}
\label{eq:app-projected-equivalence}
\end{equation}
where the resulting map is understood within $\mathcal H_{G,N}$.
The physical projected Floquet dynamics can therefore be implemented
using two local XY chains with opposite hopping parameters, without
explicitly applying the fermionic reordering transformation. This
identity requires single occupancy only at the input and output of
the hopping evolution. The unprojected matrix $\calV_F(J,-J)$ is
not, in general, identical to $\calU_{F,\mathrm{site}}$ on the full
Fock space.

For example, for two sites in the singly occupied $S^z=0$ subspace,
the projected hopping with equal and opposite row parameters gives,
respectively, in the occupation-configuration order corresponding to
$(\ket{\up,\dw},\ket{\dw,\up})$ with the phases of each convention,
\begin{equation}
M_{1,2}^{\mathrm{spin}}=
\begin{pmatrix}c^2&-s^2\\-s^2&c^2\end{pmatrix},\qquad
M_{1,2}^{\mathrm{site}}=
\begin{pmatrix}c^2&s^2\\s^2&c^2\end{pmatrix}.
\end{equation}
The exchange amplitudes are $(-is)^2=-s^2$ and
$(-is)(is)=s^2$, respectively. The second matrix is the physical
site-spin representation of the projected gate in
Eq.~\eqref{eq:projected-gate}. In the opposite-sign implementation,
the projected qubit amplitudes coincide with the physical site-spin
amplitudes up to the common sign $\gamma_N$. In particular, the Dicke
state of Eq.~\eqref{eq:dicke-state-exact} is represented by a uniform
superposition in each fixed-$N$ sector. Operators connecting different
$N$ sectors must retain the relative sector phases. For example,
the physical $S_j^+$ in this qubit encoding acts on a fixed-$N$
singly occupied input as $(-1)^N a_{j\up}^\dagger a_{j\dw}$,
since $\gamma_{N+1}\gamma_N=(-1)^N$. All spin operators in the main
text are defined in the physical site-spin basis.

\section{One-magnon exact solution}
\label{App:one-magnon solution}

Here we derive the exact one-magnon spectral equation,
Eq.~\eqref{eq:one_magnon_spectral_equation}, using the open-chain factorization established in Sec.~\ref{sec:factorization}. In the one-magnon basis $\ket{j}$ introduced in Sec.~\ref{sec:descendants}, the projected bond gate $M_{j,j+1}$ is represented by the $L\times L$ matrix
\begin{equation}
B_{j,j+1} =
I_{j-1}\oplus
\begin{pmatrix}
c^2 & s^2\\
s^2 & c^2
\end{pmatrix}
\oplus I_{L-j-1}.
\end{equation}
Here $I_k$ is the $k\times k$ identity matrix in the
one-magnon position basis, with dimension-zero blocks
omitted. The central block follows directly from
Eq.~\eqref{eq:two-site-swap-form}.

We calculate the eigenvalues using the isospectral
staircase product
$\calM_{\mathrm{stair}}|_{N=1}=B_{L-1,L}\cdots B_{1,2}$.
Its eigenvectors generally differ from those of the
physical brickwork operator, which is used for the
time evolution throughout this work. For brevity,
we set $r=\cos(4J)=c^2-s^2=c^4-s^4$ in this appendix.

Let $\ket{\xi}=\sum_{j=1}^{L}\xi_j|j\rangle$ be a right
eigenvector of the staircase operator with eigenvalue
$\lambda$. We denote by $\widetilde \xi_j$ the amplitude
arriving at site $j$ during the left-to-right staircase
sweep, with $\widetilde \xi_1 = \xi_1$. The eigenvalue equation then gives
\begin{equation}
\begin{aligned}
\lambda \xi_j &= c^2\widetilde \xi_j+s^2\xi_{j+1},\\
\widetilde \xi_{j+1} &= s^2\widetilde \xi_j+c^2\xi_{j+1},
\end{aligned}
\qquad 1\leq j\leq L-1.
\end{equation}
At the right boundary, $\widetilde \xi_L=\lambda \xi_L$.
Eliminating the intermediate amplitudes gives
\begin{equation}
 s^2\xi_{j+2}-(\lambda-r)\xi_{j+1}+s^2\lambda \xi_j=0,
 \quad 1\leq j\leq L-2,
 \label{eq:app-one-magnon-recurrence}
\end{equation}
with boundary conditions
\begin{equation}
 \begin{aligned}
 s^2\xi_2=(\lambda-c^2)\xi_1,\quad s^2\lambda \xi_{L-1}=(c^2\lambda-r)\xi_L.
 \end{aligned}
 \label{eq:app-one-magnon-boundaries}
\end{equation}

For $0<J<\pi/4$ and $r\ne0$, all gates are invertible and
$\lambda\ne0$. Set
\begin{equation}
 \lambda=\mu^2,\qquad \xi_j=\mu^{j-1}w_j,\qquad
 2s^2\mu\cos q=\mu^2-r.
 \label{eq:recurrence_substitution}
\end{equation}
Then $w_{j+2}-2\cos q\,w_{j+1}+w_j=0$. The boundaries become
$w_1=\mu w_0$ and $w_{L+1}=\mu w_L$ in terms of two auxiliary
amplitudes. A left-boundary solution, with $w_0=1$, is
\begin{equation}
 w_j=\frac{\mu\sin(jq)-\sin[(j-1)q]}{\sin q}.
\end{equation}
The right boundary reduces to
\begin{equation}
 \frac{c^2}{s^2}(\lambda-1)\frac{\sin(Lq)}{\sin q}=0.
 \label{eq:app-standing-wave-condition}
\end{equation}
The solution $\lambda=1$ corresponds to the uniform
Dicke state, obtained from $\mu=1$ and $q\to0$.
For the remaining eigenvalues, the boundary condition
quantizes the wavenumber as $q_m=m\pi/L$,
with $1\leq m\leq L-1$. Squaring the last relation in
Eq.~\eqref{eq:recurrence_substitution} gives
\begin{equation}
 (\lambda-r)^2=4s^4\lambda\cos^2q_m.
\end{equation}
Since $r+2s^4\cos^2q=c^4+s^4\cos(2q)=A(q)$, this is exactly
Eq.~\eqref{eq:one_magnon_spectral_equation}.
The replacement $(\mu,q)\mapsto(-\mu,\pi-q)$ gives the same
physical eigenvector up to normalization, so $m$ and $L-m$ must not
be counted twice. Each $0<q_m<\pi/2$ contributes the two roots in
Eq.~\eqref{eq:one-magnon-roots}. For even $L$, $q=\pi/2$ instead
contributes the single eigenvalue $\lambda=r$.

For completeness, these results can be assembled into the
characteristic polynomial for even $L$:
\begin{equation}
 \begin{aligned}
 \chi_L(\lambda)&=(\lambda-1)(\ld-r)
 \prod_{m=1}^{L/2-1}
 [\lambda^2-2A(q_m)\lambda+r^2],
 \end{aligned}
 \label{eq:one-magnon-characteristic}
\end{equation}
which reproduces the complete one-magnon spectrum presented in Sec.~\ref{sec:descendants}, accounting for all $L$ eigenvalues, including the Dicke eigenvalue and the unpaired eigenvalue $\lambda=r$.

We next examine whether the degeneracies of the paired eigenvalues correspond to exceptional points. A vanishing discriminant alone establishes coincident eigenvalues, but identifying an EP requires coalescence of the eigenvectors. This distinction matters dynamically because an EP permits a polynomial factor multiplying exponential decay.
For $0<q_m<\pi/2$, the threshold in
Eq.~\eqref{eq:one_magnon_EP} gives
\begin{equation}
 \lambda_{m,\rm EP}=-r_{\rm EP}
 =\frac{1-\sin q_m}{1+\sin q_m}>0.
\end{equation}
It is a double root of one quadratic factor in
Eq.~\eqref{eq:one-magnon-characteristic}. The other paired values of
$A(q_m)$ are distinct, and this root differs from both $1$ and
$r_{\rm EP}$.

The left boundary in Eq.~\eqref{eq:app-one-magnon-boundaries} fixes $\xi_2$ from $\xi_1$, and the recurrence then fixes every remaining
component. Taking $\xi_1=0$ would give only the zero vector. Thus the
double eigenvalue has only one independent eigenvector and forms a
$2\times2$ Jordan block. Since $r_{\mathrm{EP}}\neq0$, every bond matrix $B_{j,j+1}$ is invertible, and cyclic reorderings of the gates are related by similarity transformations.
The same Jordan block occurs in the brickwork circuit. This proves the second-order EP asserted in Sec.~\ref{sec:complexification}.
If $\ket{\phi}$ and $\ket{\chi}$ satisfy
$(\calM-\lambda I)\ket{\phi}=0$ and
$(\calM-\lambda I)\ket{\chi}=\ket{\phi}$ in this block, then
\begin{equation}
\calM^t\ket{\chi}=\lambda^t\ket{\chi}
                  +t\lambda^{t-1}\ket{\phi}.
\end{equation}
Exactly at the EP, a pure exponential is therefore insufficient to describe a general initial component in the merging pair.

We finally consider the triplet point and the two unitary
endpoints separately.
At $J=\pi/8$, the singlet amplitude $r$ vanishes,
so the parametrization in Eq.~\eqref{eq:recurrence_substitution}, which assumes $\mu\neq 0$, does not describe zero eigenvalues directly. Nevertheless, the characteristic polynomial in Eq.~\eqref{eq:one-magnon-characteristic} remains valid by continuity. For even $L$, the nonzero eigenvalues are $\lambda=1$ and $\lambda=\cos^2(m\pi/L)$ for $m=1,\ldots,L/2-1$, while $\lambda=0$ has algebraic multiplicity $L/2$.
Because the bond matrices are noninvertible at this point, equality of characteristic polynomials does not necessarily imply identical Jordan structures for the staircase and brickwork operators.
At $J=0$, every projected bond gate is the identity, and all eigenvalues equal one. At $J=\pi/4$, every bond gate becomes a physical spin SWAP. The staircase operator implements a cyclic permutation with eigenvalues $e^{2\pi i k/L}$, $k=0,\ldots,L-1$. The brickwork operator has the same one-magnon spectrum and implements the site cycle in Eq.~\eqref{eq:swap-site-cycle}. Both endpoints are unitary, with all eigenvalues having unit modulus.

\section{Numerical methods}
\label{app:numerics}

\subsection{Projected Hilbert space and exact diagonalization}

Within the Gutzwiller-projected subspace, each physical site
carries a spin-$1/2$ degree of freedom. In a sector with $N$
up spins, we use the site-spin basis $\{|\mathbf{n}\rangle:|\mathbf{n}|=N\}$ defined in Sec.~\ref{sec:dicke-convergence}, with dimension $d_N=\binom{L}{N}$. For open chains, we construct the Floquet matrix $\mathcal{M}_N$ directly from the projected two-site gates $M_{j,j+1}=c^2 I_{j,j+1}+s^2\Sigma_{j,j+1}$
[Eq.~\eqref{eq:two-site-swap-form}], applying the odd-bond layer before the even-bond layer as in Eqs.~\eqref{eq:open-chain-factorization} and \eqref{eq:even-odd-factorization}. By the exact open-chain factorization, this construction is equivalent to the projected fermionic representation in App.~\ref{App:fermion_ordering}.

Most ED calculations are performed within a fixed-$N$ sector, corresponding to fixed total magnetization $S_{\mathrm{tot}}^z=N-L/2$, without further symmetry decomposition. For the total-spin-resolved decay rates in
Fig.~\ref{fig:Gamma_min}, we additionally decompose the zero-magnetization sector $N=L/2$ by diagonalizing the Hermitian operator
\begin{equation}
\mathbf{S}_{\mathrm{tot}}^2
=\sum_{j<k}\Sigma_{j,k}
+\frac{L(4-L)}{4}I,
\end{equation}
where $\Sigma_{j,k}$ exchanges the physical spins at sites
$j$ and $k$. Let $\mathcal{W}_S$ contain the orthonormal eigenvectors
with eigenvalue $S(S+1)$. Since $[\mathcal{M}_N,\mathbf{S}_{\mathrm{tot}}^2]=0$, the matrices $\mathcal{W}_S^\dagger\mathcal{M}^{\phantom{\dg}}_N \mathcal{W}^{\phantom{\dg}}_S$ form invariant blocks. We diagonalize each block using a general non-Hermitian eigensolver and obtain $\Gamma_{S,\min}$ from its largest eigenvalue modulus, as defined in Eq.~\eqref{eq:spin-resolved-min-rate}. The one-magnon-descendant spectrum is checked against the exact results of App.~\ref{App:one-magnon solution}.

\subsection{Matrix-product-state evolution}

The MPS calculations use the Tensor Network Python library
(TeNPy)~\cite{Hauschild2018}. Each MPS site represents one
rung of the occupation ladder, with local dimension $d=4$
and ordered basis
$(|0,0\rangle,|0,1\rangle,|1,0\rangle,|1,1\rangle)$.
This representation retains empty and doubly occupied
configurations during the hopping layers. We impose U(1)
conservation of $N_\uparrow=N$, with local charges
$(0,0,1,1)$. The down-spin particle number is also conserved,
with $N_\downarrow=L-N$ for the initial states considered here.
No SU(2) symmetry is imposed on the MPS tensors.

The two-rung hopping gate is constructed from
$U^{(\up)}_{j,j+1}(J)$ and $U^{(\dw)}_{j,j+1}(-J)$, where the latter
is the complex conjugate of the row gate in
Eq.~\eqref{eq:app-row-gate}. This construction reproduces the
projected fermionic dynamics in physical site-spin coordinates,
as established in Eq.~\eqref{eq:app-projected-equivalence}.
Each Floquet period consists of the odd- and even-bond hopping
layers followed by the on-site Gutzwiller projectors
$p_j=\operatorname{diag}(0,1,1,0)$.
We apply the two-site gates using the time-evolving block
decimation (TEBD) algorithm, in which each gate is contracted
with the neighboring MPS tensors, followed by a singular-value
decomposition (SVD) and truncation. Since the Floquet circuit
is defined by a sequence of finite two-site gates, no additional Suzuki--Trotter approximation is introduced.
The numerical approximation arises from MPS truncation,
controlled by the maximum bond dimension and singular-value
thresholds. Convergence is checked by increasing the bond
dimension and comparing small-system trajectories with ED.

All observables are evaluated from the normalized projected
state. The physical spin operator on a rung is represented by
$\sigma_j^z=\operatorname{diag}(0,-1,1,0)$, and the connected
correlation $C_{j,k}^{zz}(t)$ is calculated according to
Eq.~\eqref{eq:correlation-definition}. The bulk-averaged nearest-neighbor correlation
used in Figs.~\ref{fig:Dt_collapse} and \ref{fig:tL_collapse} excludes $b=\lfloor L/8\rfloor$ sites at each boundary:
\begin{equation}
\overline{C}_{\mathrm{conn}}^{zz}(t)
=\frac{1}{L-2b-1}
\sum_{j=b+1}^{L-b-1}C_{j,j+1}^{zz}(t).
\end{equation}
The half-chain von Neumann entropy is obtained from the
Schmidt spectrum across the central bond. In a fixed-$N$
sector, the Dicke overlap can be evaluated by a product-bra
contraction,
\begin{equation}
\langle D_L^N|\psi_t\rangle
=\binom{L}{N}^{-1/2}
\left[
\bigotimes_{j=1}^{L}
(\langle\downarrow|+\langle\uparrow|)_j
\right]|\psi_t\rangle.
\end{equation}
Only the fixed-$N$ components contribute to this contraction.
Finally, the normalized residuals in Fig.~\ref{fig:tL_collapse} are defined as
\begin{align}\label{eq:residual_observables}
R_O(t)=[O(t)-O_D]/[O(0)-O_D],
\end{align}
for $O\in\{F_D,\overline{C}_{\mathrm{conn}}^{zz},S_{\mathrm{vN}}\}$,
where $O_D$ denotes the corresponding Dicke-state value
derived in Sec.~\ref{sec:dicke-observables}.


\section{Finite-size scaling and initial-state dependence of the Dicke fidelity}
\label{app:initial-state}

\begin{figure}
 \centering
 \includegraphics[width=1.0\linewidth]{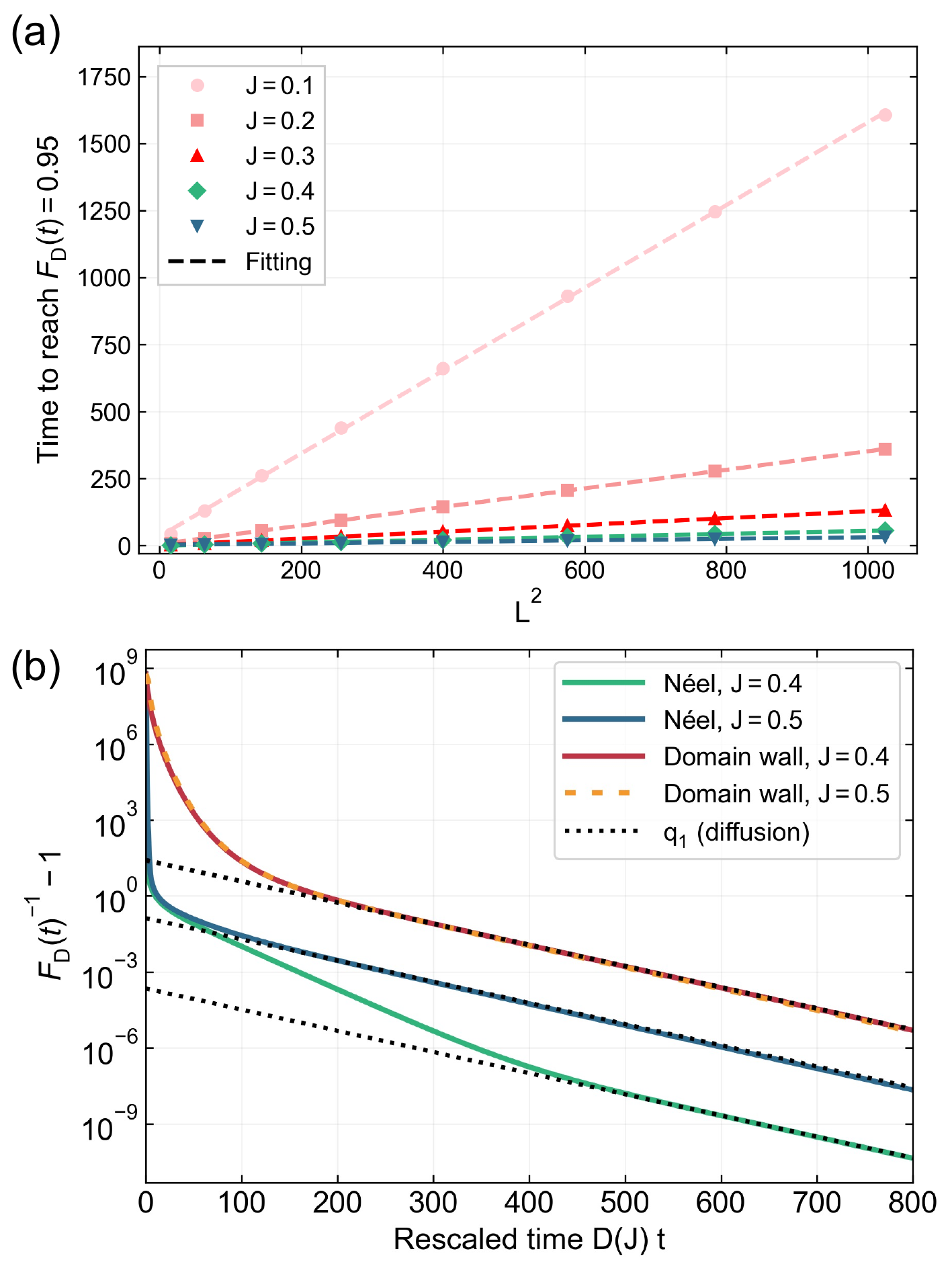}
 \caption{Finite-size scaling and initial-state dependence of the Dicke fidelity in MPS time evolution. (a) Time required for the N\'eel state to reach $F_D=0.95$, plotted against $L^2$ for different $J$ values. Dashed lines are linear fits in $L^2$ with a free intercept over $L=4,8,\ldots,32$, with $R^2>0.999$ for each $J$. (b) Inverse-fidelity deviation $F_D^{-1}(t)-1$ versus $D(J)t$ for N\'eel and domain-wall initial states at $L=32$. The N\'eel curves extend the corresponding traces in Fig.~\ref{fig:Dt_collapse} to $D(J)t=800$. Black dotted lines show the diffusive $q_1$-mode prediction $\propto \exp[-2q_1^2D(J)t]$, with $q_1=\pi/L$. Their amplitudes are calculated from biorthogonal projections onto the corresponding one-magnon Floquet eigenmode relative to the Dicke amplitude, without
fitting to the MPS data. The $J=0.4$ N\'eel curve approaches the predicted slope only for $D(J)t\gtrsim500$, whereas the two domain-wall curves follow it at earlier rescaled times.}
 \label{fig:fidelity_analysis}
\end{figure}

In this appendix, we examine how the time required to reach a fixed Dicke fidelity scales with system size and how the initial state affects the onset of the slow diffusive tail.

In Fig.~\ref{fig:fidelity_analysis}(a), we extend the finite-size analysis in Fig.~\ref{fig:decay_FSS} to several couplings by plotting the time required to reach $F_D=0.95$ against $L^2$. For each coupling shown, this time is approximately linear in $L^2$ over the eight system sizes $L=4,8,12,16,20,24,28,32$, consistent with the diffusive exponent $z=2$. The time to reach a fixed fidelity depends on both the decay rates and the amplitudes of the decaying modes, so its $L^2$ coefficient need not coincide with that of the amplitude relaxation time in Eq.~\eqref{eq:diffusion_time}.

At fixed size, the mode amplitudes also determine when the slowest mode becomes visible. Fig.~\ref{fig:fidelity_analysis}(b) compares N\'eel and domain-wall
initial states at $L=32$, extending the N\'eel trajectories in Fig.~\ref{fig:Dt_collapse} to $D(J)t=800$. The $J=0.4$ N\'eel curve has a much longer transient before approaching the $q_1$ reference slope. To understand this behavior, we examine the action of the first odd-bond layer on the one-magnon-descendant component near the triplet point, $J=\pi/8$.

Consider first $L=4$, and denote by $\ket{ij}$ the configuration with up spins at sites $i$ and $j$. In the one-magnon sector, a state $\ket{f}=\sum_j f_j\ket{j}$ has $S=1$ if it is orthogonal to the fully symmetric $S=2$ Dicke state, so
$\sum_j f_j=0$. Its zero-magnetization descendant satisfies $\langle ij\rvert S_{\mathrm{tot}}^+\lvert f\rangle=f_i+f_j$. For the N\'eel state
$\ket{13}=\ket{\up\dw\up\dw}$, this overlap is $f_1+f_3=(f_1-f_2+f_3-f_4)/2$, which selects the staggered one-magnon combination. The $S=1$ component of $\ket{13}$ is therefore proportional to
\begin{equation}
\begin{aligned}
\ket{13}-\ket{24}
&=\ket{t_0}_{12}\ket{s}_{34}
 +\ket{s}_{12}\ket{t_0}_{34}.
\end{aligned}
\end{equation}
Each term contains exactly one singlet on the odd bonds
$(1,2)$ and $(3,4)$. Note that Eq.~\eqref{eq:projected-gate} therefore gives
\begin{equation}
\mathcal{M}_o\bigl(\ket{13}-\ket{24}\bigr)
=\cos(4J)\bigl(\ket{13}-\ket{24}\bigr).
\end{equation}
At $J=\pi/8$, the first odd-bond layer thus annihilates the
$S=1$ component of the N\'eel state.

The same cancellation holds for any even open chain with the odd
layer applied first. Set $N=L/2$ and consider a general
one-magnon state $\ket{f}=\sum_j f_j\ket{j}$ with $\sum_j f_j=0$, which has total spin $S=S_{\max}-1$. Its zero-magnetization descendant is
$(S_{\mathrm{tot}}^+)^{N-1}\lvert f\rangle$. For the N\'eel
state $\ket{\psi_0}
=\ket{\up\dw\cdots\up\dw}$, the overlap is
\begin{equation}
\begin{aligned}
\langle\psi_0\rvert(S_{\mathrm{tot}}^+)^{N-1}\lvert f\rangle
&=(N-1)!\sum_{j\,\mathrm{odd}}f_j\\
&=\frac{(N-1)!}{2}\sum_{j=1}^{L}(-1)^{j-1}f_j.
\end{aligned}
\end{equation}
The factorial counts the possible orders of raising the remaining $N-1$ spins, and the second equality uses $\sum_j f_j=0$. Since spin raising has the same normalization factor throughout this fixed-spin subspace, the overlap selects the staggered one-magnon vector $\sum_j(-1)^{j-1}\ket{j}$. Writing it as
$\sum_{r=1}^{L/2}(\ket{2r-1}-\ket{2r})$ shows that each term contains a singlet on one odd bond and fully polarized triplets on all other odd bonds. Hence
$\mathcal{M}_o$ multiplies this entire vector by a single factor $\cos(4J)$. Because $[\mathcal{M}_o,S_{\mathrm{tot}}^+]=0$, the same factor applies to its zero-magnetization descendant. Thus the $S=S_{\max}-1$ component of the N\'eel state is removed exactly at $J=\pi/8$ for every even $L$. Conservation of total spin prevents this component from being regenerated later.

The domain-wall state provides a useful contrast. For $L=4$, $\ket{12}
=\ket{\up\up\dw\dw}$ selects the one-magnon amplitudes $(1,1,-1,-1)$, since
$f_1+f_2=(f_1+f_2-f_3-f_4)/2$. Its $S=1$ component is therefore
proportional to
\begin{equation}
\begin{aligned}
\ket{12}-\ket{34}
&=\ket{t_{+}}_{12}\ket{t_{-}}_{34}
 -\ket{t_{-}}_{12}\ket{t_{+}}_{34}.
\end{aligned}
\end{equation}
Both odd bonds are triplets in each term, so this component is unchanged by $\mathcal{M}_o$, including at $J=\pi/8$. The centered domain wall at $L=32$ has the same alignment: its wall lies between two odd-bond pairs. The first odd layer therefore leaves this initial state unchanged and, since it preserves total spin, also leaves its $S=S_{\max}-1$ component unchanged.

These different first-layer actions explain the contrasting
relaxation curves in Fig.~\ref{fig:fidelity_analysis}(b).
At $J=0.4$, $\cos(4J)\simeq-0.029$, so the N\'eel
descendant amplitude is strongly reduced while the Dicke
amplitude remains unchanged under the unnormalized
evolution. Its squared-norm ratio to the Dicke component
is reduced by $\cos^2(4J)$ in the first odd layer.
Consistent with this suppression, the $q_1$-mode prefactors,
calculated from the exact one-magnon eigenvectors through
biorthogonal projection without fitting to the MPS data,
are approximately $2.2\times10^{-4}$ and $25.5$ for the
N\'eel and domain-wall states, respectively, at $J=0.4$.
Faster contributions can therefore dominate the earlier
N\'eel relaxation before the weak $q_1$ tail becomes visible.
For $D(J)t\gtrsim500$, the N\'eel curve approaches the slope predicted by the diffusion limit
Eq.~\eqref{eq:fidelity-single-mode} with
$\Gamma_1\simeq D(J)q_1^2$,
\begin{equation}
F_D^{-1}(t)-1\propto\exp[-2D(J)q_1^2t],
\qquad q_1=\frac{\pi}{L}.
\end{equation}
The domain-wall curves at $J=0.4$ and $0.5$ approach this
slope earlier and nearly coincide when plotted against
$D(J)t$. Although both initial states have the same
$F_D(0)=\binom{L}{L/2}^{-1}$, their different descendant
structures determine how soon the predicted diffusive
tail becomes visible.

\section{Effective all-pair singlet filtering near the SWAP point}
\label{app:effective_all_pair_filtering}

For $\pi/8<J<\pi/4$, the projected two-site gate has the
exact factorization
$M_{j,j+1}=\Sigma_{j,j+1}e^{-\kappa P^s_{j,j+1}}$,
where $\kappa=-\ln[-\cos(4J)]$. To derive the coarse-grained
filtering in Sec.~\ref{sec:swap-filtering}, we track the
original spin labels exchanged by the SWAP network over
$L/2$ Floquet periods on an even open chain.

For any pair of spin labels $a,b$, including non-neighbors,
we define
$P^s_{a,b}=(I-\Sigma_{a,b})/2
=1/4-\mathbf S_a\cdot\mathbf S_b$.
Conjugation by a SWAP relabels the spin operators. In
particular,
\begin{equation}
 P^s_{j+1,j+2}\Sigma^{\phantom{s}}_{j,j+1}
 =\Sigma^{\phantom{s}}_{j,j+1}P^s_{j,j+2}.
 \label{eq:Q_Sigma_swap}
\end{equation}
The same identity holds for the exponential filters.

List the adjacent exchanges in chronological order as
$\Sigma_1,\ldots,\Sigma_K$, with $P_\ell^s$ denoting the
singlet projector on the bond exchanged at step $\ell$.
Writing $M_\ell=\Sigma_\ell e^{-\kappa P_\ell^s}$ and
defining $\mathcal V_0=I$ and
$\mathcal V_\ell=\Sigma_\ell\cdots\Sigma_1$, repeated
conjugation gives
\begin{equation}
 \begin{aligned}
 \mathcal M^{L/2}
 &=M_K\cdots M_1 =\mathcal V_K e^{-\kappa\widetilde P_K}
       \cdots e^{-\kappa\widetilde P_1},
 \end{aligned}
 \label{eq:app-routed-filters}
\end{equation}
where
$\widetilde P_\ell=
\mathcal V_{\ell-1}^{\dagger}P_\ell^s\mathcal V_{\ell-1}$.
Thus, each $\widetilde P_\ell$ acts on the two original
spin labels meeting at exchange $\ell$.

Each Floquet period contains $L-1$ adjacent exchanges,
so over $L/2$ periods their number is
$K=L(L-1)/2$. The pure SWAP network implements spatial
reversal, $\mathcal V_K=\mathcal R$. Since reversal
inverts the relative order of every pair of labels, each
pair must cross at least once. There are exactly
$\binom{L}{2}=K$ such pairs, and each adjacent exchange
changes the relative order of only one pair. Therefore
every pair crosses exactly once, giving
\begin{equation}
 \sum_{\ell=1}^{K}\widetilde P_\ell
 =\sum_{a<b}P^s_{a,b}
 \equiv P^s_{\rm all}.
\end{equation}
Expanding the ordered product in
Eq.~\eqref{eq:app-routed-filters} to first order in
$\kappa$ then yields
\begin{equation}
 \mathcal M^{L/2}
 =\mathcal R\left[
 I-\kappa P^s_{\rm all}+O_L(\kappa^2)
 \right],
\end{equation}
which establishes Eq.~\eqref{eq:half-orbit-filtering}.
Here the remainder is bounded in operator norm at
fixed $L$.

The all-pair operator is permutation invariant and
satisfies
$P^s_{\rm all}
=[S_{\max}(S_{\max}+1)I-\mathbf S_{\rm tot}^2]/2$.
In particular, it commutes with $\mathcal R$.
Since both the exact half-orbit evolution and
$\mathcal R e^{-\kappa P^s_{\rm all}}$ are contractions,
repeating the half-orbit $n$ times accumulates an
error of order $O_L(n\kappa^2)$. Consequently, at
$T=nL/2$,
\begin{equation}
 \begin{aligned}
 \mathcal M^T
 &=\mathcal M_{\rm SWAP}^T
 \exp\left[-\frac{2\kappa T}{L}P^s_{\rm all}\right]+O_L(n\kappa^2).
 \end{aligned}
\end{equation}
In the limit $\kappa\to0$ at fixed $L$ with
$\kappa T$ bounded, the correction vanishes.
This recovers the filtering envelope in
Eq.~\eqref{eq:swap-envelope}, from which the
spin-dependent decay rate in
Eq.~\eqref{eq:Gamma_S_kappa_SWAP_point} follows.

Because the individual pair filters need not commute,
higher-order corrections are not generally captured by
the all-pair exponential. Moreover, the error bound is
not uniform in $L$. The present expansion therefore
determines the leading coarse-grained envelope at fixed
size, but not the detailed oscillatory waveform at fixed
$\kappa L$. The latter is obtained from the exact
one-magnon-descendant dynamics in App.~\ref{app:exact-swap-curve}.


\section{One-magnon-descendant contribution to the fidelity residual}
\label{app:exact-swap-curve}

We derive the one-magnon-descendant reference curve in
Fig.~\ref{fig:oscillation_FSS}. We consider an even open chain in the
zero-magnetization sector $N=L/2$ and use the brickwork evolution. Although SU(2) symmetry relates the descendant
and one-magnon spectra, evaluating the time-dependent norm requires
a norm-preserving map between the corresponding subspaces.

Let $|j\rangle$ be the one-magnon basis introduced in Sec.~\ref{sec:descendants}. The uniform state $|D_L^1\rangle=L^{-1/2}\sum_j|j\rangle$ is the one-magnon Dicke state. The brickwork Floquet matrix in this sector is
\begin{equation}
\calM_1=\left(\prod_{j=2,4,\ldots,L-2}B_{j,j+1}\right)
     \left(\prod_{j=1,3,\ldots,L-1}B_{j,j+1}\right),
 \label{eq:app-curve-brickwork}
\end{equation}
where $B_{j,j+1}$ is the projected bond matrix defined in App.~\ref{App:one-magnon solution}. The factors within each layer commute, and $|D_L^1\rangle$ is both a right and left eigenvector of $\calM_1$ with eigenvalue one.

We use the physical spin configurations $|\mathbf n\rangle$ of
Sec.~\ref{sec:dicke-convergence}, with $\mathbf n=(n_1,\ldots,n_L)$,
$n_j=1$ ($0$) for spin up (down), and
$|\mathbf n|=\sum_jn_j=N=L/2$. Define the map $\calT$ from the one-magnon space to this zero-magnetization sector by
\begin{equation}
 \calT_{\mathbf n,j}=
 \frac{n_j-1/2}{\sqrt{\binom{L-2}{N-1}}},
 \qquad N=L/2.
 \label{eq:app-descendant-map}
\end{equation}
For any one-magnon vector $|f\rangle=\sum_j f_j|j\rangle$ orthogonal to $|D_L^1\rangle$, we have $\sum_j f_j=0$, so the subtraction of $1/2$ does not affect $\calT|f\rangle$. The corresponding descendant is given by
\begin{align}
\calT\ket{f} = \frac{\left(S_{\rm tot}^{+}\right)^{N-1}\ket{f}}{(N-1)!\sqrt{\binom{L-2}{N-1}}}
\end{align}
Together with global SU(2) symmetry, this yields
\begin{align}
\calM_{L/2} \calT=\calT\calM_1,
\end{align}
and
\begin{equation}
 \begin{aligned}
 \calT^\dagger \calT= \calI-|D_L^1\rangle\langle D_L^1|,\qquad \calT\calT^\dagger=\Pi_{S_{\max}-1},
 \end{aligned}
 \label{eq:app-descendant-isometry}
\end{equation}
where $\Pi_{S_{\max}-1}$ is the orthogonal projector onto the $S=S_{\max}-1$ sector at $N=L/2$, equivalently
$\mathcal{W}^{\phantom{\dg}}_{S_{\max}-1}\mathcal{W}_{S_{\max}-1}^\dagger$ in the notation of App.~\ref{app:numerics}.
The image of $\calT$ spans this $(L-1)$-dimensional sector. Thus $\calT$ preserves norms on the subspace orthogonal to $|D_L^1\rangle$ and intertwines its dynamics with the full descendant-sector evolution, including nonorthogonal-mode interference.

For an initial state
$|\psi_0\rangle=|\mathbf n_0\rangle$, define the normalized one-magnon vector $|f_0\rangle=\sum_j f_{0,j}|j\rangle$ with
\begin{equation}
 f_{0,j}=\frac{2n_{0,j}-1}{\sqrt L}.
 \label{eq:app-product-descendant-vector}
\end{equation}
For the N\'eel state, $f_{0,j}=(-1)^{j-1}/\sqrt L$.
The Dicke amplitude is
$c_D=\langle D_L^{L/2}|\psi_0\rangle=\binom{L}{L/2}^{-1/2}$,
and the map gives
$\calT^\dagger|\psi_0\rangle=\sqrt{L-1}\,c_D|f_0\rangle$.
Therefore, Eq.~\eqref{eq:app-descendant-isometry} implies
\begin{equation}
 \|\Pi_{S_{\max}-1}\mathcal M^t|\psi_0\rangle\|^2
 =(L-1)|c_D|^2\|\calM_1^t|f_0\rangle\|^2.
 \label{eq:vid_descendant_norm_map}
\end{equation}
This identity holds exactly for the projected open-chain circuit at any $J$. The factor $L-1$ is the initial descendant-to-Dicke weight ratio of a zero-magnetization product state, rather than the number of complex Floquet modes.

To connect with Fig.~\ref{fig:oscillation_FSS}, decompose the unnormalized state as
$\mathcal M^t|\psi_0\rangle
=c_D|D_L^{L/2}\rangle+|\psi_{\rm desc}(t)\rangle
+|\psi_{\rm rest}(t)\rangle$, where
$|\psi_{\rm desc}(t)\rangle
=\Pi_{S_{\max}-1}\mathcal M^t|\psi_0\rangle$ and
$|\psi_{\rm rest}(t)\rangle$ contains total-spin sectors
$S\leq S_{\max}-2$. These components are mutually orthogonal,
and $c_D$ remains constant under the unnormalized evolution.
The inverse-fidelity deviation therefore admits the
exact decomposition
\begin{equation}
 \begin{aligned}
 \frac{\bigl[F_D^{-1}(t)-1\bigr]}{L-1}
 &=\|\calM_1^t|f_0\rangle\|^2+\frac{\|\psi_{\rm rest}(t)\|^2}
 {(L-1)|c_D|^2}.
 \end{aligned}
 \label{eq:vid_exact_sector_residual}
\end{equation}
The second term is nonnegative, and neglecting it retains the exact descendant-sector contribution rather than the full many-body residual. Multiplying Eq.~\eqref{eq:vid_exact_sector_residual} by $e^{2\kappa t}$ and keeping its first term only, gives the compensated residual plotted in
Fig.~\ref{fig:oscillation_FSS}.
At $t=0$, the descendant term equals one, whereas the complete left-hand side equals $[\binom{L}{L/2}-1]/(L-1)$. Therefore, keeping only the contribution from the one-magnon descendant is intended for capturing the long-time dynamics instead of the early-time transient behaviors.

For the reference curve in Fig.~\ref{fig:oscillation_FSS}, we
choose $L=1024$ and $g=\kappa L=1$.
The corresponding coupling on the near-SWAP branch is $J=\left[\pi-\arccos(e^{-g/L})\right]/4$.
Starting from the staggered $|f_0\rangle$ defined above,
we iterate the one-magnon brickwork operator, $|f_{t+1}\rangle=\calM_1(J,L)|f_t\rangle$.
The vector is propagated without renormalization. The reference is $e^{2gt/L}\langle f_t|f_t\rangle$, plotted against
$t/L$. This evolution retains all
one-magnon-descendant modes without fitting frequencies,
phases, or amplitudes. It uses the physical brickwork operator,
not the isospectral staircase operator of App.~\ref{App:one-magnon solution}. 
The result is exact within the $S=S_{\max}-1$ sector
at $L=1024$, but omits lower-spin contributions to
the full many-body fidelity and is not a
thermodynamic-limit solution.

\bibliography{Gutzwiller_refs}

\end{document}